\documentclass[11pt,a4paper]{article}
\usepackage{amsmath,amssymb,amsthm,mathtools,mathrsfs,geometry,hyperref}

\usepackage{tikz}
\usetikzlibrary{arrows.meta,positioning}
\hypersetup{hidelinks,pdftitle={Obstructions to Infinite-Volume Dynamics on the Resolvent CCR Algebra},pdfauthor={Tomohiro Kanda}}
\numberwithin{equation}{section}
\newtheorem{theorem}{Theorem}[section]
\newtheorem{proposition}[theorem]{Proposition}
\newtheorem{lemma}[theorem]{Lemma}
\newtheorem{corollary}[theorem]{Corollary}
\newtheorem{fact}[theorem]{Fact}
\theoremstyle{definition}
\newtheorem{definition}[theorem]{Definition}

\theoremstyle{remark}
\newtheorem*{remark}{Remark}
\newcommand{\R}{\mathcal R}

\title{Obstructions to Infinite-Volume Dynamics on the Resolvent CCR Algebra}
\author{Tomohiro Kanda\\[3pt]
{\small \texttt{math.kanda.1103@gmail.com}}}
\date{}
\begin{document}
\maketitle
\begin{abstract}
We study dynamical obstructions in the resolvent CCR algebra under bounded anharmonic perturbations of linear symplectic flows. For finite complex measure averages of $C_0$ functions of fields, we establish membership in finite dimensions and use the known boundary-localization formula to compute the essential norm, and characterize membership in infinite dimensions by the vanishing of the diffuse component of the operator average. Under a positive-energy condition with a bounded generator, for nonzero field directions, potentials and times, membership of time averages is equivalent to finite support of the frequency spectral measure. For finitely many bounded perturbations, invariance at a fixed time is characterized by coincidence with the relative evolution associated with finite-dimensional cyclic directions. On infinite connected graphs of bounded degree with quadratic edge couplings, we establish norm limits on the $\ell^1$ algebra relative to a fixed infinite harmonic flow, for bounded on-site perturbations satisfying a Fourier moment condition. Free-boundary and, on nearest-neighbor lattices, periodic-boundary approximations converge strongly* to the same limit, which fails to preserve the resolvent algebra at sufficiently small nonzero times. For uncoupled oscillators, centered $\ell^2$ field resolvents belong to the algebra exactly for $\ell^1$ coefficients or times when the one-site relative evolution is the identity, with distance $1/(2|\lambda|)$ otherwise. We classify exceptional times by eigenvalue shifts and realize their periods by Darboux transformations. We also characterize the existence of uncentered limits.
\end{abstract}


\tableofcontents
\section{Introduction and Main Results}
\subsection{Mathematical Problem and Motivation}
An algebra of bounded observables generated by unbounded canonical observables must be sufficiently large to describe their dynamics and must possess a structure suitable for analyzing states and limits. Motivated by difficulties with dynamical invariance of the Weyl CCR algebra, Buchholz--Grundling \cite{BG} introduced a different CCR algebra generated by field resolvents. Although positive results are available for potential perturbations in finite degrees of freedom and for bounded lattice interactions, it is not obvious which observable algebra is preserved when linear flows involving infinitely many degrees of freedom are combined with nonlinear perturbations. We treat existence of dynamics and preservation of a prescribed $C^*$-algebra as separate questions.

Let $G=(\mathcal V,\mathcal E)$ be a connected, undirected simple graph of uniformly bounded vertex degree. For a finite set $\Lambda\Subset\mathcal V$, define the free-boundary Hamiltonian by
\begin{equation}\label{eq:main-H}
 H_\Lambda=\sum_{x\in\Lambda}\left(\frac{P_x^2}{2m}+\frac a2Q_x^2+gV(Q_x)\right)
 +\frac J2\sum_{\{x,y\}\in\mathcal E:\,x,y\in\Lambda}(Q_x-Q_y)^2
\end{equation}
where $m,a>0$, $J\geq0$, $g\in\mathbb R$, and $V\in C_0(\mathbb R;\mathbb R)$. The nearest-neighbor lattice $\mathcal V=\mathbb Z^d$ is a special case. For the full-graph commutator estimates, we additionally assume the existence of an integrable Fourier density $\widehat V$ satisfying
\begin{equation}\label{eq:V-moments}
 V(q)=\frac1{2\pi}\int_{\mathbb R}\widehat V(u)e^{iuq}\,du,\qquad
 M_j=\frac1{2\pi}\int_{\mathbb R}|u|^j|\widehat V(u)|\,du,\quad M_0+M_2<\infty
\end{equation}
We do not assume $V\in L^1$ itself, and interpret the Fourier transform distributionally if necessary. This assumption implies $M_1<\infty$ and $\|V^{(j)}\|_\infty\le M_j$ ($j=1,2$). No smallness of the coupling constant or Fourier moments is required.

We distinguish the observable algebras associated with
\[
 X_0=c_{00}(\mathcal V;\mathbb R^2),\quad X_1=\ell^1(\mathcal V;\mathbb R^2),\quad X_2=X=\ell^2(\mathcal V;\mathbb R^2),
 \qquad \R_0\subset\R_1\subset\R_2
\]
where $\R_j$ denotes the natural image of the resolvent algebra of the corresponding symplectic space. Extension from finite support to $\ell^2$ accommodates the linear flow but does not guarantee invariance under nonlinear dynamics. Moreover, density of $X_0$ in $\ell^2$ must not be confused with norm density of $\R_0$ in $\R_2$.

We identify $\R_j=\R(X_j,\sigma|_{X_j})$ ($j=0,1,2$), where $\sigma$ is the canonical symplectic form defined in Section 2. The notation $\Lambda\Subset\mathcal V$ means a finite subset.

\paragraph{Gaussian double well.}
For example, if $g=1$ and $V(q)=be^{-cq^2}$ ($b,c>0$), then $\widehat V(u)=b\sqrt{\pi/c}e^{-u^2/(4c)}$, and $M_0=b$, $M_1=2b\sqrt{c/\pi}$, $M_2=2bc$. The potential $U(q)=aq^2/2+V(q)$ has a double well when $2bc>a$, with minima and barrier given by
\[
 q_\pm=\pm\sqrt{c^{-1}\log(2bc/a)},\qquad U(0)-U(q_\pm)=b-\frac{a}{2c}(1+\log(2bc/a)).
\]
Since $\|V''\|_\infty=2bc$, a smallness assumption such as $\|V''\|_\infty<a$ excludes this example. We allow such strong anharmonicity but do not claim existence of a phase transition.

\subsection{Two Mechanisms of Dynamical Obstruction}
For a bounded symplectic generator $B$, write $T_t=e^{tB}$ and $C_t(F)=\int_0^t V(\phi(T_sF))\,ds$ for the strong integral and $\nu_F$ for the vector spectral measure of $\sqrt{-B^2}$ in the positive-energy inner product (Section 6). Set $\operatorname{dist}(D,\mathcal A)=\inf_{A\in\mathcal A}\|D-A\|$. For uncoupled oscillators put $h_0=P^2/(2m)+aQ^2/2$, $h=h_0+gV(Q)$, and $\mathcal T_{\mathrm{exc}}=\{t:e^{ith}e^{-ith_0}=I\}$. The centered resolvent $\widetilde R_t(\lambda,F)$ denotes the resolvent of the sum of evolved local fields after subtracting their free-vacuum expectations (Theorem~\ref{thm:alltime}).
The first mechanism is the infinite dimensionality of the cyclic subspace of the free flow. Set $Y_F=\operatorname{span}_{\mathbb R}\{B^nF:n\ge0\}$. Under the positive-energy condition, for $F\ne0$ and $t\ne0$, membership of the time integral of a nonzero real $C_0$ potential is equivalent to finiteness of the support of the frequency measure $\nu_F$. This obstruction can arise even for finitely many perturbations. Moreover, for finitely many signed perturbations, all-time invariance is equivalent to vanishing of the sum of perturbations in infinite-dimensional cyclic directions; at each fixed time, coincidence with the relative evolution in finite-dimensional cyclic directions alone is necessary and sufficient.

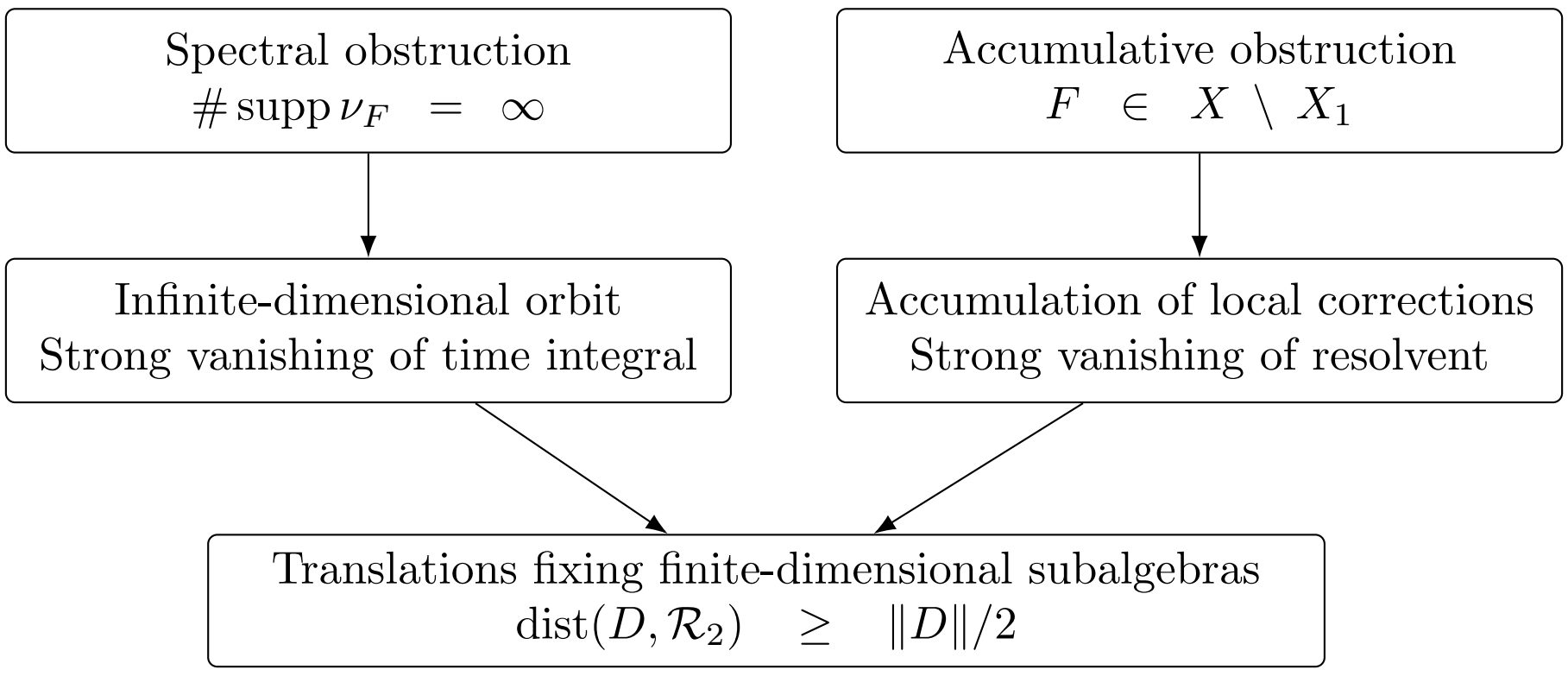
\begin{figure}[htbp]
\centering
\begin{tikzpicture}[>=Latex, every node/.style={font=\small}, box/.style={draw,rounded corners=2pt,align=center,minimum height=11mm,text width=53mm}]
\node[box] (a) {Spectral obstruction\\$\#\operatorname{supp}\nu_F=\infty$};
\node[box,right=8mm of a] (b) {Accumulative obstruction\\$F\in X\setminus X_1$};
\node[box,below=8mm of a] (c) {Infinite-dimensional orbit\\Strong vanishing of time integral};
\node[box,below=8mm of b] (d) {Accumulation of local corrections\\Strong vanishing of resolvent};
\node[draw,rounded corners=2pt,align=center,below=10mm of c,xshift=30.5mm,text width=83mm] (e) {Translations fixing finite-dimensional subalgebras\\$\operatorname{dist}(D,\R_2)\ge\|D\|/2$};
\draw[->] (a)--(c);\draw[->] (b)--(d);\draw[->] (c)--(e);\draw[->] (d)--(e);
\end{tikzpicture}
\caption{Two dynamical obstructions and a common criterion for non-membership (schematic, under the assumptions of the main theorems).}\label{fig:obstructions}
\end{figure}

The second mechanism is the accumulation of infinitely many local nonlinear corrections. Although each cyclic subspace of an uncoupled oscillator system is finite-dimensional, the centered resolvent $\widetilde R_t(\lambda,F)$ of a general real two-component field $F\in X\setminus X_1$ satisfies, at every time except those at which the one-site relative evolution is the identity,
\[
 \operatorname{dist}(\widetilde R_t(\lambda,F),\R_2)=\frac{1}{2|\lambda|}
\]
Both classifications are stated precisely below; Figure~\ref{fig:obstructions} summarizes the common non-membership criterion.
\subsection{Main Results}
The central results are the invariance classification in Main III and the accumulative obstruction in Main V. Main I and II provide the foundations for the former, and Main IV applies them to coupled oscillators. We prove the following five main theorems; precise assumptions and representations are specified in each theorem.
\begin{description}
\item[Main Theorem I (Theorem~\ref{thm:finite-cyclic})] For $F\ne0$ with a finite-dimensional nondegenerate cyclic space $Y_F=\operatorname{span}_{\mathbb R}\{B^nF:n\ge0\}$, for every real $V\in C_0(\mathbb R)$ and $t\in\mathbb R$, the operator $C_t(F)=\int_0^tV(\phi(T_sF))ds$ belongs to $\R(Y_F,\sigma)$ and is compact in its irreducible regular representation. Membership and the essential norm for general finite complex measure averages are given in Theorem\ \ref{thm:measure-finite}.
\item[Main Theorem II (Theorem~\ref{thm:infinite-cyclic})] For infinite-dimensional cyclic spaces, for every real $V\in C_0(\mathbb R)$ and $t\in\mathbb R$, \[\operatorname{dist}(C_t(F),\R(X,\sigma))\ge\|C_t(F)\|/2.\] In particular, non-membership follows if $V\ge0$, $V\not\equiv0$, and $t\ne0$. The classification into finite-dimensionally concentrated and diffuse measure components is given in Theorem\ \ref{thm:measure-infinite}.
\item[Main Theorem III (Theorems~\ref{thm:spectral}, \ref{thm:mixed})] Under the positive-energy condition, for $F\ne0$ and $t\ne0$, membership of the time integral of a nonzero real $C_0$ potential is characterized by finite support of the frequency measure. For finitely many bounded perturbations, all-time invariance is equivalent to vanishing of the sum of perturbations in infinite-dimensional cyclic directions. Cancellation among signed perturbations is allowed. The fixed-time criterion is \eqref{eq:fixed-time}.
\item[Main Theorem IV (Theorem~\ref{thm:graphmain})] On a general infinite graph of bounded degree with $J>0$, under the Fourier moment condition \eqref{eq:V-moments}, finite perturbation approximations relative to fixed harmonic dynamics converge in norm for $\ell^1$ directions. Free-boundary approximations converge strongly* to the same limit, as do periodic-boundary approximations on the nearest-neighbor lattice $\mathbb Z^d$ (Proposition~\ref{prop:periodicboundary}). Nevertheless, nonzero perturbations take even local momentum resolvents outside the extended resolvent algebra at sufficiently small nonzero times.
\item[Main Theorem V (Theorems~\ref{thm:alltime}, \ref{thm:exception})] For uncoupled oscillators ($J=0$), the $\ell^1$ algebra is invariant. A centered resolvent belongs to the algebra precisely when $F\in X_1$ or the time is exceptional, meaning that the one-site relative evolution is the identity. The distance in the non-membership case is $1/(2|\lambda|)$. Exceptional times are classified by eigenvalue shifts, and Theorem\ \ref{thm:darboux-period} realizes all integer multiples of the half-period.
\end{description}
The all-time classification applies to arbitrary real two-component fields without assuming evenness of the potential.
The spectral obstruction in Main I--IV arises from infinite-dimensional orbits, whereas the accumulative obstruction of Main V can arise even with only finitely many frequencies. These results concern failure to preserve the resolvent algebra, not nonexistence of infinite-volume dynamics in general.
\subsection{Relation to Previous Work}
\paragraph{The Weyl CCR algebra and finite degrees of freedom.}
Fannes--Verbeure \cite[Lemma II.3 and Theorems II.5--II.6]{FV} studied invariance of the Weyl CCR algebra under $P^2/2+\lambda V(Q)$. In particular, assuming invariance for all coupling constants, they derived the necessary condition that the integrated first-order perturbation commutator belong to the algebra. Their negative results concern this setting and should not be identified with our fixed-coupling theorems for the resolvent algebra (one must distinguish the all-coupling assumption in Lemma II.3 from the statements of the subsequent theorems). Buchholz--Grundling \cite[Proposition 6.1]{BG} treated decaying potential perturbations in one degree of freedom; \cite[Proposition 7.1]{BG} constructed lattice dynamics of independent harmonic oscillators with bounded nearest-neighbor potentials. The finite-dimensional compact ideal and the passage from time integrals to Dyson series are essential. Our finite-dimensional result explains compactness through nondegeneracy and dimension of cyclic subspaces rather than a single frequency or a particular coordinate representation.

\paragraph{Lattice dynamics on quasi-local algebras.}
Kanda--Matsui \cite[Theorems 1.1, 1.2 and 3.3]{KM} considered the one-dimensional lattice model
\[
 \sum_x(P_x^2+\omega^2Q_x^2+V(Q_x))+\sum_x\varphi(Q_x-Q_{x+1})
\]
and established finite-volume invariance, norm limits on the quasi-local algebra, and relative norm continuity with respect to independent on-site dynamics for smooth rapidly decreasing on-site and edge potentials. Their principal aim was construction and uniqueness of regular KMS states; their discussion of models with quadratic edge couplings in Eq. (1.5) of the introduction is one motivation of the present work. Our on-site perturbations are bounded, however, and do not include the unbounded polynomial potentials mentioned there.

Buchholz \cite[Proposition 3.4]{B} considered independent harmonic oscillators with bounded $C_0$ nearest-neighbor interactions on lattices of arbitrary dimension, constructing infinite-volume dynamics preserving the quasi-local resolvent algebra and a point-norm continuous subalgebra weakly dense in regular representations. The algebra in Section 2 of that work is generated by field resolvents involving finitely many sites. The edge coupling in \eqref{eq:main-H} with $J>0$ is unbounded, so the bounded-interaction theorem does not directly apply. Our negative results for $J=0$ concern $\R_2$ and do not contradict known invariance of the quasi-local algebra.

\paragraph{Previous examples of non-invariance of the resolvent algebra.}
Buchholz \cite[Lemmas 6.4 and 6.5]{B} compared strong limits under conjugation by dilation unitaries for the one-particle relativistic Hamiltonian $\sqrt{P^2+m^2}$, giving an example where the resolvent algebra is not invariant for $t\ne0$. In particular, scaling limits of algebra elements are scalar, whereas the limit of the evolved position resolvent is not. We therefore claim neither non-invariance itself nor its detection through strong limits of unitary conjugations as new. Our focus is on translations fixing finite-dimensional subalgebras, yielding a lower bound on distance from infinite-dimensional orbits, and a separate distance formula for accumulation of infinitely many local bounded perturbations. The translation automorphisms themselves are based on \cite[Proposition 3.7]{BG}.

\paragraph{Lieb--Robinson estimates and infinite-volume limits.}
Nachtergaele, Raz, Schlein and Sims \cite[Theorems 3.1 and 4.1]{NRSS} obtained Weyl commutator bounds for harmonic and anharmonic lattices with periodic boundary conditions. For real $C^1$ potentials, the latter theorem assumes $V'\in L^1$ and $\int |u||\widehat{V'}(u)|du<\infty$. These assumptions differ from our Fourier-density condition \eqref{eq:V-moments}, although Schwartz potentials satisfy both.

Nachtergaele--Schlein--Sims--Starr--Zagrebnov \cite[Theorem 5.1]{N} obtained norm limits of Weyl operators in $\ell^1$ directions by fixing the infinite-volume harmonic dynamics and increasing only the perturbation region. That theorem uses the harmonic propagation estimates in Section 4.1, the second Fourier-measure moment condition in Eq. (4.26), and the first moment condition in Eq. (5.1), yielding weakly continuous dynamics. The integral iteration of commutators in Eqs. (4.22) and (4.29) of that work is also a method used in our propagation estimates. Thus neither existence of such norm limits nor the commutator iteration method is first established here. Resolvent norm limits also follow from their Weyl limits via the Laplace representation. We give a direct proof using weighted row and column sums for arbitrary bounded-degree graphs and investigate agreement with free-boundary finite-volume limits and circumstances in which the norm limit fails to belong to the original resolvent algebra. The framework of unbounded on-site terms and bounded interactions in \cite{NS} likewise does not allow one to regard the unbounded quadratic edge coupling as a bounded interaction.

\paragraph{Relation to recent work.}
Van Nuland \cite[Theorems 3.6, 3.7]{VQ} constructed the resolvent algebra by Weyl quantization and established strict deformation quantization. The correction concerning surjectivity of Berezin quantization \cite{VQP} withdraws that claim while retaining injectivity and norm density of the image. Our work does not use surjectivity of Berezin quantization but directly proves decay at infinity of time-integrated symbols along the flow. Buchholz \cite[Theorems 3.7, 3.8, 4.5]{BID} related the dimension of the symplectic space to chains of primitive ideals, the type I property, and existence of a minimal ideal. We instead classify membership of perturbation time integrals by the dimension of generator-dependent cyclic subspaces. Corollary\ \ref{cor:ideal-spectral} makes the connection explicit. Van Nuland--van de Ven \cite{NV} constructed dynamics and point-norm continuous subalgebras of the commutative resolvent algebra for classical infinite-particle systems. Propagation estimates for classical oscillator systems by Koot--van de Ven \cite{KV} are also related but concern a different question from membership in the quantum noncommutative algebra. The totality of basic resolvents established by Buchholz--van Nuland \cite{BN} means that their linear span is norm dense in the algebra; it does not directly guarantee invariance under nonlinear evolution. Using these known structures, we obtain membership classifications for general measure averages and an explicit essential-norm formula in terms of restricted measures, a fixed-time classification for finitely many perturbations, and exact non-membership distances and arithmetic classifications of exceptional times for uncoupled systems. Georgescu--Iftimovici \cite{GI} established the grading of the field $C^*$-algebra by finite-dimensional subspaces, the associated projection morphisms, and the description of the essential spectrum by hyperplane localizations. The general essential-norm identity used in Theorem~\ref{thm:measure-finite} follows from that quotient description (or by applying their essential-spectrum formula to $A^*A$). We use this formula and identify the localized measure averages explicitly; the general localization identity itself is not a novelty claim. Our use of translations to detect non-membership is related to their localization method, while the quantitative distance estimates below apply also to operators not already known to belong to the algebra. Isospectral deformations themselves are known \cite{Mielnik}; their role here is to realize exceptional times. 

\subsection{Organization of the Paper}
Section 2 reviews the algebra and representations; Sections 3--5 analyze cyclic spaces and membership of time integrals. Section 6 proves the spectral classification and invariance for finite perturbations. Sections 7--8 discuss applications to general infinite graphs and thermodynamic limits. Section 9 establishes the accumulative obstruction for uncoupled oscillators. Section 10 discusses scope and alternative observable algebras. Appendix A gives proofs of the Lieb--Robinson and double-commutator estimates; Appendix B treats a position-potential-only comparison model.
\section{Basic Results on the Resolvent CCR Algebra}
We consider both general strongly symplectic real Hilbert spaces and concrete graph examples.

\subsection{Symplectic spaces}
Let the real space of finitely supported vectors and its Hilbert-space extension be
\[
 X_0=c_{00}(\mathcal V;\mathbb R^2),\qquad
 X=\ell^2(\mathcal V;\mathbb R^2)
\]
For $F=(f,g),G=(h,k)\in X$, define
\[
 \sigma(F,G)=\langle f,k\rangle-\langle g,h\rangle
\]
This is a strong symplectic form. In general, strong symplecticity means that $G\mapsto\sigma(G,\cdot)$ is a bounded isomorphism from $X$ onto its continuous real dual $X^*$. Writing the finitely supported fields as
$\phi(F)=\sum_x(f(x)Q_x+g(x)P_x)$, we have on a suitable common dense domain
$[\phi(F),\phi(G)]=i\sigma(F,G)\mathbf 1$ (with $\hbar=1$).

\subsection{Definition of the resolvent CCR algebra}
We follow Buchholz--Grundling \cite{BG}. Consider a general real symplectic space $(Y,\sigma)$.
\begin{definition}[Resolvent CCR algebra]\label{res:auto-1}
The unital $*$-algebra $\R_{\mathrm{alg}}(Y,\sigma)$ is defined by formal generators
$R(\lambda,F)$ ($\lambda\in\mathbb R\setminus\{0\}$, $F\in Y$) and the following relations:
\begin{align}
 R(\lambda,F)-R(\mu,F)
 &=i(\mu-\lambda)R(\lambda,F)R(\mu,F),\\
 R(\lambda,F)^*&=R(-\lambda,F),\\
 [R(\lambda,F),R(\mu,G)]
 &=i\sigma(F,G)R(\lambda,F)R(\mu,G)^2R(\lambda,F),\\
 \nu R(\nu\lambda,\nu F)&=R(\lambda,F),\\
 R(\lambda,F)R(\mu,G)
 &=R(\lambda+\mu,F+G)\bigl(R(\lambda,F)+R(\mu,G)\notag\\
 &\qquad+i\sigma(F,G)R(\lambda,F)^2R(\mu,G)\bigr),\\
 R(\lambda,0)&=-\frac{i}{\lambda}\mathbf 1.
\end{align}
Here $\lambda,\mu,\nu\ne0$, and $\lambda+\mu\ne0$ in the fifth relation.
Using the universal seminorm over all GNS representations of states,
\[
 \|A\|_u=\sup_{\omega}\|\pi_\omega(A)\|
\]
we quotient by its null space and complete the resulting algebra. The resulting unital $C^*$-algebra is denoted by
$\R(Y,\sigma)$. The validity of this universal construction is established in \cite{BG}.
\end{definition}

\begin{definition}[Regular representation]\label{res:auto-2}
A representation $\pi$ is regular if, for every $F\in Y$ and $\lambda\ne0$,
$\ker\pi(R(\lambda,F))=\{0\}$. A state is regular if its GNS representation is regular.
\end{definition}
\begin{fact}[{\cite[Theorems 3.6, 4.2 and 4.10]{BG}}]\label{res:auto-3}
By \cite{BG}, in a regular representation there exist self-adjoint operators $\phi_\pi(F)$ such that
\[
 \pi(R(\lambda,F))=(i\lambda\mathbf 1-\phi_\pi(F))^{-1}
\]
The corresponding Weyl operators $W(F)=e^{i\phi_\pi(F)}$ belong to $\pi(\R)''$ and satisfy $W(F)W(G)=e^{-i\sigma(F,G)/2}W(F+G)$. Regular representations are faithful. Since the symplectic space is nondegenerate, $\|R(\lambda,F)\| = |\lambda|^{-1}$.
\end{fact}
\begin{fact}[{\cite[Theorem 3.6(v)]{BG}}]\label{res:auto-4}
By the universality of \cite{BG}, if $S:Y\to Y$ is a bijective real-linear symplectic transformation, then
\[
 \alpha_S(R(\lambda,F))=R(\lambda,SF)
\]
extends uniquely to an automorphism of $\R(Y,\sigma)$. This follows from preservation of the relations and use of the inverse transformation $S^{-1}$.
\end{fact}

The following is an important fact about the resolvent algebra.
\begin{fact}[{\cite[Theorem 5.4]{BG}}]\label{res:auto-5}
In an irreducible regular Schr\"odinger representation $\pi$ of a finite-dimensional nondegenerate real symplectic space $(Y,\sigma)$, one has $\mathcal K(\mathcal H_\pi)\subset\pi(\R(Y,\sigma))$.
\end{fact}

\paragraph{Fact (Dimension and ideal structure; \cite[Theorems 3.7, 3.8, 4.5]{BID}).}
For a nondegenerate real symplectic space $Y$, let $L(\mathcal A)$ denote the supremum of the number of ideals in strict inclusion chains of primitive ideals of $\mathcal A$. Then
\[L(\R(Y,\sigma))=\begin{cases}\frac12\dim Y+1,&\dim Y<\infty,\\ \infty,&\dim Y=\infty.\end{cases}\]
The resolvent algebra is nuclear, and it is of type I if and only if $Y$ is finite-dimensional. In finite dimensions, the intersection of all nonzero closed two-sided ideals coincides with the compact ideal in an irreducible regular representation; in infinite dimensions, this intersection is zero. The type I property here concerns the $C^*$-algebra, not the factor type of the bicommutant of a particular representation.

\subsection{Local and extended algebras}
Let $X_\Lambda=\{F\in X_0:\operatorname{supp}F\subset\Lambda\}$ and
$\R_\Lambda=\R(X_\Lambda,\sigma|_{X_\Lambda})$. Via the natural embeddings (\cite[Theorem 4.9(i)--(ii)]{BG}), we identify
\[
 \R_{\mathrm{loc}}=\overline{\bigcup_{\Lambda\Subset\mathcal V}\R_\Lambda}^{\|\cdot\|}
 =\R_0=\R(X_0,\sigma|_{X_0})\subset\R(X,\sigma)
\]
We take the extended algebra $\R(X,\sigma)$ as a candidate for the free dynamics.
Density of $X_0$ in $X$ does not imply equality of the two algebras, as we examine below.

\begin{fact}[Norm discontinuity; {\cite[Theorem 5.3(ii)]{BG}}]\label{res:auto-6}
If $F,G$ are linearly independent and $\lambda\ne0$, then $\|R(\lambda,F)-R(\lambda,G)\|\ge |\lambda|^{-1}$, with equality when $\sigma(F,G)=0$. In particular, for independent position operators $Q_1,Q_2$ and $\varepsilon\ne0$,
\[\|(i\lambda-Q_1-\varepsilon Q_2)^{-1}-(i\lambda-Q_1)^{-1}\|=|\lambda|^{-1}.\]
\end{fact}

\begin{lemma}[Linear subspaces and resolvent algebras]\label{lem:local-membership}
For any nondegenerate real-linear subspace $D\subset X$, any $F\in X$, and $\lambda\in\mathbb R\setminus\{0\}$,
\begin{equation}
R(\lambda,F)\in\R(D,\sigma)\quad\Longleftrightarrow\quad F\in D.
\end{equation}
\end{lemma}
\begin{proof}
Sufficiency is immediate from the definition. Suppose $F\notin D$. There exists a linear functional $h:X\to\mathbb R$ satisfying $h|_D=0$ and $h(F)=1$ (define it on $D+\mathbb RF$ and extend using a Hamel basis). Continuity is not required.
By \cite[Proposition 3.7]{BG}, there exists an automorphism $\beta_h$ determined by $\beta_h(R(z,G))=R(z+ih(G),G)$ ($z\in\mathbb C\setminus i\mathbb R$). In a regular representation the resolvent with complex argument is represented by $(iz-\phi(G))^{-1}$.
Since $h|_D=0$, $\beta_h$ fixes $\R(D,\sigma)$ pointwise. Thus, if $R(\lambda,F)\in\R(D,\sigma)$, then
\begin{equation}
R(\lambda,F)=R(\lambda+i,F).
\end{equation}
In a regular representation $\pi$, set $A=\phi_\pi(F)$. The resolvent identity yields
\begin{equation}
0=(i\lambda-A)^{-1}-(i\lambda-1-A)^{-1}
=-(i\lambda-A)^{-1}(i\lambda-1-A)^{-1}.
\end{equation}
The right-hand side is the product of two injective operators on a nonzero Hilbert space, and is therefore nonzero. This contradiction proves necessity.
\end{proof}
\begin{lemma}[Limits in regular representations]\label{lem:regular-strong-limit}
Let $\pi$ be a regular representation of $\R(X,\sigma)$ and suppose that its Weyl representation $F\mapsto W_\pi(F)$ is strongly continuous in the norm topology of $X$. If $F_n\to F$ in $X$, then for any $\lambda\in\mathbb R\setminus\{0\}$,
\begin{equation}
\pi(R(\lambda,F_n))\longrightarrow\pi(R(\lambda,F))\quad\text{(strongly*)}.
\end{equation}
\end{lemma}
\begin{proof}
Assume $\lambda>0$. Writing $W_\pi(F)=e^{i\phi_\pi(F)}$, the spectral theorem gives
\begin{equation}
\pi(R(\lambda,F))=-i\int_0^\infty e^{-\lambda s}W_\pi(-sF)\,ds
\end{equation}
as a strong operator integral. For every $\xi\in\mathcal H_\pi$,
\begin{align*}
&\|[\pi(R(\lambda,F_n))-\pi(R(\lambda,F))]\xi\|\\
&\quad\leq\int_0^\infty e^{-\lambda s}
\|[W_\pi(-sF_n)-W_\pi(-sF)]\xi\|\,ds.
\end{align*}
By assumption the integrand converges to zero for every $s$ and is dominated by $2e^{-\lambda s}\|\xi\|$. Dominated convergence gives strong convergence. For the adjoints, replace $W_\pi(-sF)$ with $W_\pi(sF)$ in the integral representation and argue similarly. For $\lambda<0$, use $R(\lambda,F)^*=R(-\lambda,F)$.
\end{proof}
Ordinary regularity alone does not imply the above strong continuity with respect to the norm topology of $X$. Moreover, this lemma establishes convergence in a representation, not norm convergence or membership of the limit in the observable algebra.
\begin{corollary}[Invariance of the local algebra under harmonic dynamics]\label{res:auto-9}
For the automorphism $\alpha_T$ corresponding to a symplectic automorphism $T:X\to X$,
\begin{equation}
\alpha_T(\R(X_0,\sigma))\subseteq\R(X_0,\sigma)
\quad\Longleftrightarrow\quad T(X_0)\subseteq X_0.
\end{equation}
In particular, $\alpha_T(\R(X_0,\sigma))=\R(X_0,\sigma)$ is equivalent to $T(X_0)=X_0$.
\end{corollary}
\begin{proof}
Sufficiency follows from the transformation formula for generators. Necessity follows by applying Lemma~\ref{lem:local-membership} to each $F\in X_0$. For equality, apply the same argument to $T^{-1}$.
\end{proof}
\paragraph{Three algebras and representations.}
The inclusions of $\R_j$ are generally strict by the preceding membership lemma. We fix a Weyl representation strongly continuous in the Hilbert topology and omit the representation symbol by faithfulness. If $V\in C_0(\mathbb R)$, then $V(\phi(F))\in\R(X,\sigma)$; if $F_n\to F$, then $V(\phi(F_n))\to V(\phi(F))$ strongly*. This follows from uniform approximation of $C_0(\mathbb R)$ by the algebra generated by resolvents and the preceding lemma. Any finite collection of directions is contained in a finite-dimensional nondegenerate subspace (by algebraic extension of a symplectic basis), so the union of such subalgebras is norm dense.

The following elementary distance estimate uses a translation argument related to the localization methods of \cite{GI}. It does not assume that the operator being tested belongs to the field algebra.
\begin{lemma}[Translations and distance estimates]\label{lem:distance}
Let $D\in\mathcal B(\mathcal H)$. Suppose that for every finite-dimensional nondegenerate subspace $E\subset X$ there exist unitary conjugations $\beta_n$ fixing $\R(E,\sigma)$ pointwise and satisfying $\beta_n(D)\to0$ strongly. Then
\[\operatorname{dist}(D,\R(X,\sigma))\ge\tfrac12\|D\|.\]
\end{lemma}
\begin{proof}
For $A\in\R(E,\sigma)$, $\|D-A\|=\|\beta_n(D)-A\|\ge\|A\|$ follows by lower semicontinuity of the norm under the strong limit (the left-hand side is independent of $n$). Hence $\|D\|\le2\|D-A\|$. Density gives the conclusion.
\end{proof}
By strong symplecticity, every continuous real-linear functional $h$ has the form $h(F)=\sigma(G,F)$, and a Weyl unitary with suitable sign implements $\phi(F)\mapsto\phi(F)+\rho h(F)I$. Denote this conjugation by $\beta_{\rho h}$. In contrast, algebraic translation automorphisms require no continuity of $h$ \cite[Proposition 3.7]{BG}. We distinguish these two notions.

\section{Symplectic Dynamics and Cyclic Subspaces}
Fix a strongly symplectic real Hilbert space $(X,\sigma)$ and a bounded real-linear operator $B$ satisfying
\begin{equation}\label{eq:symp-gen}
 \sigma(BF,G)+\sigma(F,BG)=0
\end{equation}
Then $T_t=e^{tB}$ is a norm-continuous symplectic group. Indeed, $\frac{d}{dt}\sigma(T_tF,T_tG)=0$, and its inverse is $T_{-t}$. Thus $\alpha_t^0(R(\lambda,F))=R(\lambda,T_tF)$ defines a group of automorphisms. Point-norm continuity does not hold in general.
\begin{definition}\label{res:auto-11}
For $F\ne0$, define the algebraic cyclic subspace $Y_F$ by
\[Y_F=\operatorname{span}_{\mathbb R}\{B^nF:n\in\mathbb N_0\}\]
We explicitly write $\overline{Y_F}$ when taking the closure.
\end{definition}
\begin{lemma}[Analyticity of orbits]\label{lem:orbit}
If $Y_F$ is finite-dimensional, then $\operatorname{span}\{T_sF:s\in I\}=Y_F$ for every nonempty open interval $I$. If $Y_F$ is infinite-dimensional, then for every finite-dimensional subspace $E$ there exists a continuous real-linear functional $h$ with $h|_E=0$ and $h(T_sF)\not\equiv0$. In this case $h(T_sF)\ne0$ for almost every $s$.
\end{lemma}
\begin{proof}
In the finite-dimensional case, $Y_F$ is a closed $B$-invariant space and contains the orbit. A linear functional annihilating the orbit vanishes on the whole real axis by analyticity, and annihilates every Taylor coefficient $B^nF$ at the origin. Hence the orbit spans $Y_F$. In the infinite-dimensional case choose $n$ with $B^nF\notin E$ and use Hahn--Banach to obtain $h$ annihilating $E$ but not this vector. The nonzero real-analytic function $s\mapsto h(T_sF)$ has a zero set of measure zero.
\end{proof}
\begin{lemma}[Simultaneous avoidance of annihilation of finitely many infinite-dimensional orbits]\label{lem:simultaneous}
Suppose all $Y_{F_j}$ are infinite-dimensional ($1\le j\le N$). For any finite-dimensional $E$, one can choose a continuous functional $h$ with $h|_E=0$ and $h(T_sF_j)\ne0$ a.e. $s$ for every $j$.
\end{lemma}
\begin{proof}
In the closed subspace of continuous functionals annihilating $E$, the condition $h(T_sF_j)\equiv0$ defines a proper closed subspace by Lemma\ \ref{lem:orbit}. A finite union of proper closed subspaces cannot cover a Banach space. Analyticity gives the assertion.
\end{proof}

\section{Compactness of Time-Integrated Perturbations}
In van Nuland's construction by Weyl quantization \cite[Theorems 3.6, 3.7]{VQ}, the norm closure of quantized Schwartz levees is the resolvent algebra. Our cutoff symbols are finite-dimensional Schwartz symbols and fall within that framework, but norm approximation of the time-integrated symbol itself requires separate justification. We prove compactness directly using the Calder\'on--Vaillancourt estimate and Hilbert--Schmidt approximation. The correction concerning surjectivity of Berezin quantization \cite{VQP} does not affect this proof.
Let $2r$ ($r\ge1$) be the dimension of the finite-dimensional nondegenerate symplectic space and choose canonical coordinates $z=(q,p)\in\mathbb R_q^r\times\mathbb R_p^r$. For a Schwartz symbol $a\in\mathcal S(\mathbb R^{2r})$, define its Weyl quantization on $\psi\in\mathcal S(\mathbb R^r)$ by
\[
 (\operatorname{Op}^w(a)\psi)(x)
 =(2\pi)^{-r}\int_{\mathbb R^r}\int_{\mathbb R^r}
 e^{i(x-y)\cdot p}a\left(\frac{x+y}{2},p\right)\psi(y)\,dy\,dp.
\]
For general smooth bounded symbols the formula is interpreted as an oscillatory integral between Schwartz vectors (equivalently, by distributional duality). The linear symbol of the field with coefficients $F=(f,g)$ is $f\cdot q+g\cdot p$. In symplectic dual coordinates $z_\sigma=(-p,q)$ this equals $\sigma(F,z_\sigma)$. We use this linear coordinate change when needed below. For a multi-index $\alpha\in\mathbb N_0^{2r}$ write
\[
 |\alpha|=\sum_{j=1}^{2r}\alpha_j,\qquad
 \partial^\alpha=\prod_{j=1}^{2r}\partial_{z_j}^{\alpha_j},\qquad
 \|b\|_\infty=\operatorname*{ess\,sup}_{z\in\mathbb R^{2r}}|b(z)|.
\]
Operator norms refer to $L^2(\mathbb R^r)$.
\begin{fact}[Calderón--Vaillancourt \cite{CV}]\label{res:auto-14}
For each $r\ge1$ there exist an integer $N_r\ge0$ and a constant $C_r>0$ depending only on the dimension. If $a\in C^\infty(\mathbb R^{2r})$ satisfies $\partial^\alpha a\in L^\infty$ for $|\alpha|\le N_r$, its Weyl quantization is uniquely realized as a bounded operator on $L^2(\mathbb R^r)$ and satisfies
\[\|\operatorname{Op}^w(a)\|\le C_r\sum_{|\alpha|\le N_r}\|\partial^\alpha a\|_\infty.\]
\end{fact}
\begin{lemma}[Compactness of symbols vanishing at infinity]\label{lem:weyl-compact}
Suppose $a\in C^\infty(\mathbb R^{2r})$ and all its derivatives belong to $C_0$. Then $\operatorname{Op}^w(a)$ is compact.
\end{lemma}
\begin{proof}
Choose $\chi\in C_c^\infty$ equal to one near the origin and set $a_R(z)=\chi(z/R)a(z)$. By the product rule, $\|\partial^\alpha(a-a_R)\|_\infty\to0$ for $|\alpha|\le N_r$. Indeed, terms with $1-\chi(z/R)$ are controlled by decay at infinity, while derivatives of $\chi$ of positive order acquire factors $R^{-k}$. Let $K_R(x,y)$ be the integral kernel of the quantization of $a_R\in C_c^\infty$. The change of variables $q=(x+y)/2$, $v=x-y$ has absolute Jacobian one. Plancherel's theorem in the $p$ variable therefore gives
\[
 \int |K_R(x,y)|^2\,dx\,dy
 =(2\pi)^{-r}\int |a_R(q,p)|^2\,dq\,dp.
\]
In particular, $\|\operatorname{Op}^w(a_R)\|_{\mathrm{HS}}=(2\pi)^{-r/2}\|a_R\|_{L^2}$. Each quantization is thus Hilbert--Schmidt and hence compact. The norm convergence supplied by Fact~\ref{res:auto-14} and norm closedness of the compact operators yield the conclusion.
\end{proof}
\begin{theorem}[Main Theorem I: Finite-dimensional cyclic spaces]\label{thm:finite-cyclic}
Suppose the cyclic subspace $Y_F$ of $F\ne0$ is finite-dimensional and nondegenerate. For any real $V\in C_0(\mathbb R)$ and $t\in\mathbb R$,
\[ C_t(F):=\int_0^tV(\phi(T_sF))\,ds\in\R(Y_F,\sigma).\]
Moreover, $C_t(F)$ is compact in the irreducible regular representation of $Y_F$. The integral is a strong operator integral; compactness on the entire Hilbert space of a regular representation with multiplicity is not asserted.
\end{theorem}
\begin{proof}
It suffices to take $t>0$ (for $t<0$ reverse the orientation). By the finite-dimensional Stone--von Neumann theorem, a proof in the irreducible representation suffices: in a general regular representation the operator is tensored with the identity on the multiplicity space. Let $\ell_s(z)$ be the linear symbol in canonical coordinates of $Y_F$. With the convention identifying phase space and its dual via $\sigma$, take $\ell_s(z)=\sigma(T_sF,z_\sigma)$. First suppose $V\in\mathcal S(\mathbb R)$. Fourier representation, Weyl quantization of linear fields, and Fubini's theorem for Wigner integrals between Schwartz vectors give
\begin{equation}\label{eq:weyl-symbol}
 C_t(F)=\operatorname{Op}^w(a_t),\qquad a_t(z)=\int_0^t V(\ell_s(z))ds.
\end{equation}
Specifically, $V(\phi(T_sF))=(2\pi)^{-1}\int\widehat V(u)W(uT_sF)du$ is a strong integral, and the symbol of the Weyl plane wave is $e^{iu\ell_s(z)}$. Integrability of $\widehat V$ and Schwartz Wigner functions justifies the interchange of integrals.
For every multi-index $\alpha$,
\[\partial^\alpha a_t(z)=\int_0^t c_\alpha(s)V^{(|\alpha|)}(\ell_s(z))ds\]
where $c_\alpha$ is bounded on the compact time interval. Let $|z_n|\to\infty$. Passing to a subsequence, take $z_n/|z_n|\to\theta$ ($|\theta|=1$). By Lemma\ \ref{lem:orbit} and nondegeneracy, $\ell_s(\theta)$ is a real-analytic function not identically zero. Hence for a.e. $s$, $|\ell_s(z_n)|=|z_n||\ell_s(z_n/|z_n|)|\to\infty$. Dominated convergence shows that every derivative tends to zero along this subsequence. Failure to vanish at infinity would provide a sequence with absolute values bounded below by a positive constant, a contradiction. Thus all derivatives belong to $C_0$. Compactness follows from Lemma\ \ref{lem:weyl-compact}.
For general $V\in C_0$, use uniform approximation by Schwartz functions $V_n$, the estimate $\|C_t^V-C_t^{V_n}\|\le|t|\|V-V_n\|_\infty$, and norm closedness of the compact operators. Finally use the inclusion of the finite-dimensional compact ideal from \cite[Theorem 5.4]{BG}.
\end{proof}

\subsection{General measure averages and essential norms in finite dimensions}
Let $Y$ be a nondegenerate symplectic space of positive finite dimension, represented irreducibly and regularly. A subspace $L\subset Y$ may be degenerate; $\R_L$ denotes the subalgebra of $\R(Y,\sigma)$ generated by resolvents in directions in $L$ and the identity. For a finite complex Borel measure $\nu$ and $V\in C_0(\mathbb R;\mathbb C)$, define
\begin{equation}\label{eq:measure-average}
 C_\nu(V)=\int_Y V(\phi(F))\,d\nu(F)
\end{equation}
The integral is a Bochner integral on each vector, and $\|C_\nu(V)\|\le\|V\|_\infty|\nu|(Y)$. Strong* continuity of $F\mapsto V(\phi(F))$ follows from Lemma\ \ref{lem:regular-strong-limit} and uniform function approximation.

\begin{lemma}[Weyl quantization along a subspace]\label{lem:levee-proof}
Let $L\subset Y$, let $\ell_1,\ldots,\ell_d$ be a basis of $L$, and set $\ell(z)=(\sigma(\ell_1,z_\sigma),\ldots,\sigma(\ell_d,z_\sigma))$. If $f\in\mathcal S(\mathbb R^d)$, then $\operatorname{Op}^w(f\circ\ell)\in\R_L$.
\end{lemma}
\begin{proof}
For $d=0$ the operator is scalar. For $d>0$, Fourier inversion gives
\[
 \operatorname{Op}^w(f\circ\ell)=(2\pi)^{-d}\int_{\mathbb R^d}\widehat f(u)W\Bigl(\sum_j u_j\ell_j\Bigr)du.
\]
This can be verified by integration against Wigner functions of Schwartz vectors. Applying the Weyl relations successively, the right-hand side becomes
\[
 \int h(u)\prod_{j=1}^d W(u_j\ell_j)du,
 \qquad h(u)=(2\pi)^{-d}\widehat f(u)e^{\frac i2\sum_{j<k}u_ju_k\sigma(\ell_j,\ell_k)}
\]
Here $h\in L^1$, and the norm of the integral is at most $\|h\|_1$. Finite sums of tensors of one-variable Schwartz functions are dense in $L^1(\mathbb R^d)$ (first approximate simple functions by indicators of rectangles of finite measure, then approximate each one-variable factor smoothly). For $h(u)=\prod_j h_j(u_j)$, Fubini gives the ordered product $\prod_j f_j(\phi(\ell_j))$, where $f_j(q)=\int h_j(u)e^{iuq}du\in C_0(\mathbb R)$. Each factor belongs to $\R_L$, so $L^1$ approximation and norm closedness prove the result. Nondegeneracy of $L$ is not used.
\end{proof}

Write $\mathcal K=\mathcal K(\mathcal H)$ for the compact operators in the irreducible regular representation and $\|A\|_{\rm ess}=\inf_{K\in\mathcal K}\|A-K\|$ for the essential norm.
\begin{theorem}[Membership and essential norm of finite-dimensional measure averages]\label{thm:measure-finite}
For every finite complex measure $\nu$, $C_\nu(V)\in\R(Y,\sigma)$. If $\nu$ is concentrated on a subspace $L$, then $C_\nu(V)\in\R_L$. Writing $z^\sigma=\{F:\sigma(F,z)=0\}$, we also have
\begin{equation}\label{eq:measure-essential}
 \|C_\nu(V)\|_{\rm ess}=\sup_{z\in Y\setminus\{0\}}\|C_{\nu|_{z^\sigma}}(V)\|.
\end{equation}
In particular, if $\nu\ge0$, $V\ge0$, and $V\ne0$, compactness is equivalent to $\nu(z^\sigma\setminus\{0\})=0$ for all $z\ne0$ and $\nu(\{0\})V(0)=0$.
\end{theorem}
\begin{proof}
\textit{Step 1: Subspace decomposition of the measure.}
Let $\mu=|\nu|$ and decompose the residual measure in order of dimensions $0,1,\ldots,\dim Y$. At dimension zero remove the mass at the origin. At dimension $d$, assume the residual measure assigns zero mass to every subspace of dimension at most $d-1$. Distinct $d$-dimensional subspaces intersect in dimension at most $d-1$, so those with positive residual mass are mutually disjoint in the measure-theoretic sense. For each $k\ge1$, only finitely many have mass $\ge1/k$; thus the collection with positive mass is countable. Enumerate them, restrict the measure to the Borel sets obtained by removing intersections with earlier spaces, and subtract the countable sum from the residual measure. The remainder assigns zero mass to every $d$-dimensional subspace. At the final step the entire space is processed and the remainder is zero. Multiplying by $d\nu/d\mu$ gives the analogous decomposition of the complex measure. Thus $\nu=\sum_j\nu_j$ in total variation norm, each $\nu_j$ concentrated on some subspace $L_j$ and assigning zero total variation to every proper subspace of $L_j$. If $\nu$ is initially concentrated on $L$, perform the procedure within $L$.

\textit{Step 2: Quantization of each component.}
First suppose one component $\eta=\nu_j$ has bounded support and $V\in\mathcal S(\mathbb R)$. If $L_j=0$, the average is scalar. Otherwise $w\mapsto a(w)=\int V(\sigma(F,w))d\eta(F)$ is a smooth function on the quotient $Y/L_j^\sigma$, identified with a linear complement. Bounded support justifies differentiation under the integral to arbitrary order; each derivative is an integral of a polynomial in coordinates of $F$ times $V^{(k)}(\sigma(F,w))$. If $|w_n|\to\infty$ in the quotient, pass to a subsequence with $w_n/|w_n|\to\theta$. As $\theta$ is nonzero in the quotient, $\{F\in L_j:\sigma(F,\theta)=0\}$ is a proper subspace of $L_j$. Thus for $|\eta|$-a.e. $F$, $|\sigma(F,w_n)|\to\infty$. Dominated convergence gives decay of every derivative along this subsequence. A nondecaying sequence would yield a contradiction by the same argument, so every derivative vanishes at infinity on the quotient. Apply smooth cutoffs on the quotient and the product-rule estimates of Lemma\ \ref{lem:weyl-compact}. Pull back each cutoff and the limit to canonical coordinates by $z\mapsto z_\sigma+L_j^\sigma$. The finitely many derivatives of these symbols converge uniformly; hence Calder\'on--Vaillancourt implies norm convergence of their quantizations. Each cutoff symbol has the form in Lemma\ \ref{lem:levee-proof}, so the limit is in $\R_{L_j}$. Integration against Wigner functions and Fubini identify it with $C_\eta(V)$.
For general finite measures, restrict to balls to approximate in total variation norm, and approximate $V\in C_0$ uniformly by Schwartz functions. Both yield norm approximation by the estimate in \eqref{eq:measure-average}. Summing the series of Step 1 using the same estimate establishes membership.

\textit{Step 3: Boundary formula for the essential norm.} In the irreducible regular representation, the boundary-localization theorem of \cite{GI} gives
\[P_z(A)=\operatorname*{s^*-lim}_{r\to+\infty}\operatorname{Ad}W(rz)(A),\qquad \|A\|_{\rm ess}=\sup_{z\ne0}\|P_z(A)\|.\]
The norm identity follows by applying the essential-spectrum formula to $A^*A$. Steps 1--2 establish the required membership in the field algebra, identified with the represented resolvent algebra. 
Finally, vectorwise dominated convergence gives $P_z(C_\nu(V))=C_{\nu|_{z^\sigma}}(V)$ and hence \eqref{eq:measure-essential}. In the nonnegative case, $V(\phi(F))$ for $F\ne0$ is a nonzero positive operator. Its expectation in a faithful normal state on the separable Hilbert space (e.g. positive summable weights on an orthonormal basis) is strictly positive. Thus $C_{\nu|_{z^\sigma}}(V)=0$ is equivalent to vanishing mass outside the origin and vanishing scalar contribution at the origin. The essential-norm formula gives the conclusion.
\end{proof}

\begin{lemma}[Products of strong integrals and Dyson series]\label{lem:integral-dyson}
Let $\mathcal A\subset\mathcal B(\mathcal H)$ be a unital $C^*$-algebra and $K(s)$ a bounded strongly continuous operator-valued function. If $C(t)=\int_0^tK(s)ds\in\mathcal A$ for all $t$ and $D(s)\in\mathcal A$ is norm continuous, then $\int_0^tD(s)K(s)ds\in\mathcal A$. If $K(s)$ is self-adjoint, the unitary solution of $\Gamma'(t)=i\Gamma(t)K(t)$, $\Gamma(0)=I$, belongs to $\mathcal A$.
\end{lemma}
\begin{proof}
For a partition $0=s_0<\cdots<s_n=t$, the sum $\sum_jD(s_j)(C(s_{j+1})-C(s_j))\in\mathcal A$ converges in norm to the desired integral. The error is bounded by the product of $|t|\sup_s\|K(s)\|$ and the modulus of continuity of $D$ at the mesh size. Negative times are analogous. Define the Dyson series by $D_0=I$, $D_n(t)=i\int_0^t D_{n-1}(s)K(s)ds$. Inductively each $D_n$ belongs to $\mathcal A$ and is norm continuous by the uniform integral estimate. Since $\|D_n(t)\|\le (|t|\sup\|K(s)\|)^n/n!$, the series converges in norm and solves the equation by strong differentiation. Self-adjointness implies unitarity.
\end{proof}
\begin{corollary}[Finite-volume dynamics]\label{thm:finite-invariance}
On a finite graph, \eqref{eq:main-H} preserves the finite-volume resolvent algebra for $V\in C_0(\mathbb R;\mathbb R)$.
\end{corollary}
\begin{proof}
The finite-volume matrix $K_\Lambda=aI+J\Delta_\Lambda$ is positive definite and orthogonally diagonalizable. Canonical transformation and scaling put the free Hamiltonian into the form $\sum_j\omega_j(P_j^2+Q_j^2)/2$, $\omega_j=\sqrt{\kappa_j/m}>0$. It is self-adjoint by diagonalization in the Hermite basis and remains so after addition of the bounded real potentials by Kato--Rellich \cite[Theorem X.12]{RS2}. The free generator satisfies \eqref{eq:symp-gen} and the positive-energy condition. A vector $v$ in the radical of a finite-dimensional $B$-invariant space $Y$ satisfies $\sigma(v,Bv)=0$ and is therefore zero. Main I applies to each on-site direction. Lemma\ \ref{lem:integral-dyson} gives membership of the cocycle in the finite-volume algebra; since the free flow also preserves the algebra, the full dynamics, including reverse times, defines an automorphism group. Frequency degeneracies and zero coefficients are reflected in the cyclic-space dimension, so no separate nonresonance assumption is needed.
\end{proof}

\section{Obstructions to Perturbed Dynamics}
\begin{theorem}[Main Theorem II: Infinite-dimensional cyclic spaces]\label{thm:infinite-cyclic}
Suppose $Y_F$ is infinite-dimensional. For any real $V\in C_0(\mathbb R)$ and $t\in\mathbb R$,
\[\operatorname{dist}(C_t(F),\R(X,\sigma))\ge\tfrac12\|C_t(F)\|.\]
In particular, if $V\ge0$, $V\not\equiv0$, and $t\ne0$, then $C_t(F)\notin\R(X,\sigma)$.
\end{theorem}
\begin{proof}
For an arbitrary finite-dimensional nondegenerate $E$, choose $h$ as in Lemma\ \ref{lem:orbit}. The translation fixes $\R(E,\sigma)$ pointwise. Since $h(T_sF)\ne0$ for a.e. $s$, the spectral theorem gives
\[\beta_{\rho h}(V(\phi(T_sF)))=V(\phi(T_sF)+\rho h(T_sF))\longrightarrow0\quad(\rho\to\infty)\]
in the strong topology. The operator norms are uniformly at most $\|V\|_\infty$, so vectorwise dominated convergence yields $\beta_{\rho h}(C_t(F))\to0$ strongly. Lemma\ \ref{lem:distance} gives the distance estimate. For nonzero nonnegative $V$, the field for $F\ne0$ has spectrum $\mathbb R$, so $V(\phi(F))$ is nonzero positive. Its expectation in some vector is positive at $s=0$, and remains positive near zero by strong continuity. Nonnegativity throughout the interval implies that the integral for $t\ne0$ is nonzero.
\end{proof}
\begin{remark}
For $V\ge0$, $C_t$ is positive or negative semidefinite according to the sign of $t$. Approximation by the scalar $\operatorname{sgn}(t)\|C_t\|I/2$ gives the upper bound $\|C_t\|/2$, so equality holds. Nonvanishing for signed potentials is proved under the positive-energy condition in the next section.
\end{remark}

\subsection{Classification of general measure averages in infinite dimensions}
Let $X$ be a separable real Hilbert space, with continuous nondegenerate $\sigma$ and a faithful regular representation strongly continuous in the Hilbert topology. Strong nondegeneracy of $\sigma$ is not needed in this subsection. Define averages $C_\nu(V)$ for finite complex Borel measures as in \eqref{eq:measure-average}.
\begin{lemma}[Separation of the finite-dimensionally concentrated component]\label{lem:measure-split}
Every finite complex measure $\nu$ decomposes uniquely as $\nu=\nu_{\rm fin}+\nu_{\rm inf}$, where $\nu_{\rm fin}$ is concentrated on a countable union of finite-dimensional subspaces and $|\nu_{\rm inf}|(E)=0$ for every finite-dimensional subspace $E$.
\end{lemma}
\begin{proof}
Set $\mu=|\nu|$ and $m=\sup_{\dim E<\infty}\mu(E)$. Choose finite-dimensional subspaces with $\mu(E_n)>m-1/n$, and let $L_n=E_1+\cdots+E_n$, $S=\bigcup_n L_n$. Since $\mu(L_n)\le m$, continuity from below gives $\mu(S)=m$. For every finite-dimensional $E$, $\mu(L_n+E)\le m$, so $\mu(S\cup E)\le m$. Hence $\mu(E\setminus S)=0$. Set $\nu_{\rm fin}=\nu|_S$ and $\nu_{\rm inf}=\nu|_{X\setminus S}$ to obtain existence. For two decompositions, the union of both concentrating sets is again of the same form, and both diffuse components have zero total variation on that union. Restriction to this union and its complement shows the decompositions coincide.
\end{proof}
\begin{lemma}[Generic translations satisfying finite-dimensional constraints]\label{lem:gaussian-annihilator}
For a finite-dimensional $E\subset X$ and a finite positive measure $\mu$, there exists $z\in E^\sigma$ such that $\mu(z^\sigma\setminus E)=0$.
\end{lemma}
\begin{proof}
The space $E^\sigma$ is closed. We verify $(E^\sigma)^\sigma=E$: if $F$ belongs to the left-hand side, the continuous functional $z\mapsto\sigma(F,z)$ vanishes on the common kernel of finitely many functionals $\sigma(e_j,z)$, where $e_j$ form a basis of $E$. Hence it is a linear combination of those functionals, and nondegeneracy gives $F\in E$. The reverse inclusion is immediate.
If $X$ is infinite-dimensional, choose an orthonormal basis $(u_n)$ of $E^\sigma$ and independent standard real Gaussian variables $(\xi_n)$, and put $Z=\sum_n2^{-n}\xi_nu_n$. Since $\mathbb E\sum_n4^{-n}\xi_n^2<\infty$, the series converges a.s. in Hilbert norm. In finite dimensions take a finite sum (if $E^\sigma=0$, then $E=X$ and the result is trivial). If $F\notin E$, double orthogonality implies that $\sigma(F,Z)$ is a real Gaussian with positive variance, so the probability of zero is zero. Apply Tonelli to the product of $X\setminus E$ and the probability space to obtain
\[\mathbb E\bigl[\mu(Z^\sigma\setminus E)\bigr]=\int_{X\setminus E}\mathbb P(\sigma(F,Z)=0)d\mu(F)=0\]
The integrand is measurable by Borel measurability of the continuous bilinear form. Thus a realization $z$ satisfying the conclusion exists.
\end{proof}
\begin{theorem}[Membership classification for infinite-dimensional measure averages]\label{thm:measure-infinite}
For the decomposition in Lemma\ \ref{lem:measure-split}, $C_{\nu_{\rm fin}}(V)\in\R(X,\sigma)$, and with $D=C_{\nu_{\rm inf}}(V)$,
\begin{equation}\label{eq:measure-dist}
 \tfrac12\|D\|\le\operatorname{dist}(C_\nu(V),\R(X,\sigma))\le\|D\|.
\end{equation}
Consequently, membership is equivalent to $D=0$. If $V\ge0$, $V\ne0$, and $\nu\ge0$, then $D=0$ is equivalent to $\nu_{\rm inf}=0$, and the distance is $\|D\|/2$.
\end{theorem}
\begin{proof}
We may assume the finite-dimensionally concentrated component is concentrated on the union of increasing finite-dimensional subspaces $L_n$. Each $L_n$ is contained in a finite-dimensional nondegenerate subspace. By Theorem\ \ref{thm:measure-finite}, $C_{\nu_{\rm fin}|_{L_n}}(V)$ belongs to its subalgebra. The irreducible-representation proof extends by Stone--von Neumann to general regular representations by tensoring with the identity on the multiplicity space. As the total variation of the tail tends to zero, norm convergence gives $C_{\nu_{\rm fin}}(V)\in\R$.
Fix a finite-dimensional nondegenerate $E$ and apply Lemma\ \ref{lem:gaussian-annihilator} to $\mu=|\nu_{\rm inf}|$. There exists $z\in E^\sigma$ with $\sigma(F,z)\ne0$ for $|\nu_{\rm inf}|$-a.e. $F$. Weyl conjugation fixes $\R(E,\sigma)$, and since $V\in C_0$, $\operatorname{Ad}W(rz)V(\phi(F))\to0$ strongly*. Vectorwise dominated convergence gives $\operatorname{Ad}W(rz)D\to0$ strongly*. Lemma\ \ref{lem:distance} yields the lower bound; using $C_{\nu_{\rm fin}}$ itself as approximant yields the upper bound.
In the nonnegative case $D\ge0$, approximation by $C_{\nu_{\rm fin}}+\|D\|I/2$ gives equality. To prove $D=0$ implies $\nu_{\rm inf}=0$, note separability. Even when the representation space is nonseparable, the cyclic subspace generated by all Weyl operators from any nonzero vector is separable by separability of $X$ and strong continuity of the Weyl representation; it reduces all Weyl operators. Its restricted representation is regular, so the linear field for $F\ne0$ has spectrum $\mathbb R$. A faithful normal state on this separable subspace has strictly positive expectation of $V(\phi(F))$ for all $F\ne0$. Since $\nu_{\rm inf}(\{0\})=0$, if $\nu_{\rm inf}\ne0$ the integrated expectation is positive and $D\ne0$.
\end{proof}
\begin{remark}
A time average is the special case of pushforward of Lebesgue measure under $s\mapsto T_sF$. With signed measures or functions, diffuse-component averages may cancel, so membership requires vanishing of the average $D$, not of the measure itself.
\end{remark}

\section{Spectral Characterization of Dynamical Invariance}
\subsection{Positive energy and cyclic spectral measures}
Assume that for some $c>0$,
\begin{equation}\label{eq:positive}
 \sigma(F,BF)\ge c\|F\|^2\qquad(F\in X)
\end{equation}
Then $(F,G)_B=\sigma(F,BG)$ is a real inner product equivalent to the original one. Symmetry follows from \eqref{eq:symp-gen}. In this inner product $B$ is skew-adjoint, and $L=iB$ is bounded self-adjoint on the complexification. The operator $B$ is invertible: the lower bound and boundedness of $\sigma$ give $\|BF\|\ge c'\|F\|$, hence closed range; skew-adjointness and injectivity imply dense range.
Let $\mu_F(\Delta)=(F,E_L(\Delta)F)_B$, and denote the spectral measure of $\Omega=|L|=\sqrt{-B^2}$ by $\nu_F$. Complex conjugation sends $L$ to $-L$, so $\mu_F$ is symmetric for real $F$, and $\nu_F$ is its pushforward under absolute value.

\begin{lemma}[Uniform density along infinite-dimensional cyclic orbits]\label{lem:orbit-density}
Under \eqref{eq:positive}, if $Y_F$ is infinite-dimensional, then for any compact interval $I$,
\[\overline{\{s\mapsto h(T_sF):h\in X^*\}}^{\|\cdot\|_\infty}=C(I;\mathbb R).\]
\end{lemma}
\begin{proof}
If density fails, Hahn--Banach and Riesz--Markov give a nonzero finite real signed measure $\eta$ such that $\int_I h(T_sF)d\eta(s)=0$ for every $h\in X^*$. Thus the Bochner integral $\int_I T_sF d\eta(s)=0$. By the spectral theorem,
\[0=\left\|\int_I T_sF d\eta(s)\right\|_B^2=\int |\widehat\eta(\omega)|^2d\mu_F(\omega),\qquad
\widehat\eta(z)=\int_I e^{-isz}d\eta(s).\]
Compact support makes $\widehat\eta$ entire, and continuity gives vanishing on $\operatorname{supp}\mu_F$. By the cyclic spectral theorem and polynomial approximation, infinite dimensionality means this support is infinite. Boundedness of $L$ gives a finite accumulation point. The identity theorem implies $\widehat\eta\equiv0$, and uniqueness of Fourier transforms (or vanishing of all moments by derivatives at zero followed by polynomial approximation) gives $\eta=0$, a contradiction.
\end{proof}
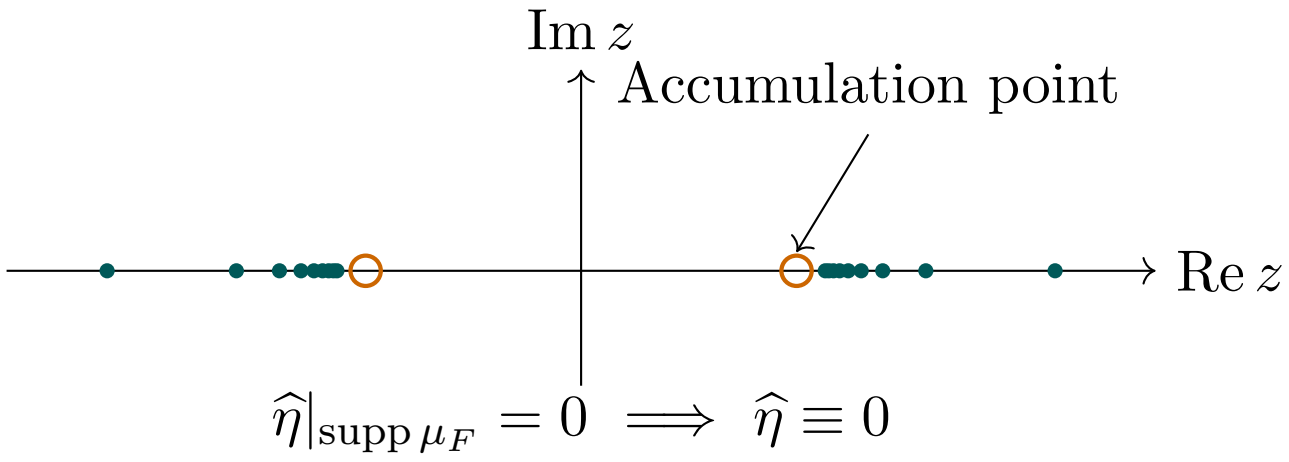
\begin{figure}[htbp]
\centering
\begin{tikzpicture}[scale=0.95]
\draw[->] (-4,0)--(4,0) node[right] {$\operatorname{Re}z$};
\draw[->] (0,-0.8)--(0,1.4) node[above] {$\operatorname{Im}z$};
\foreach \n in {1,...,9}{\fill[teal!70!black] ({1.5+1.8/\n},0) circle (1.5pt);\fill[teal!70!black] ({-1.5-1.8/\n},0) circle (1.5pt);}
\draw[orange!80!black,thick] (1.5,0) circle (3pt) (-1.5,0) circle (3pt);
\draw[->] (2,0.95) node[above] {Accumulation point} -- (1.5,0.13);
\node at (0,-1.05) {$\widehat\eta|_{\operatorname{supp}\mu_F}=0\ \Longrightarrow\ \widehat\eta\equiv0$};
\end{tikzpicture}
\caption{An accumulation point of infinite spectral support and the identity theorem for entire functions (schematic).}\label{fig:spectral-density}
\end{figure}
\begin{proposition}[Nonvanishing for signed potentials]\label{prop:signed-nonzero}
Under the assumptions of Lemma\ \ref{lem:orbit-density}, for nonzero real $V\in C_0(\mathbb R)$ and $t\ne0$, $C_t(F)\ne0$. Moreover, in a Fock representation with a Gaussian vacuum invariant under the free flow, let $\rho_F$ denote the vacuum distribution density of $\phi(F)$. Then
\[ |t|\|V*\rho_F\|_\infty\le\|C_t(F)\|\le |t|\|V\|_\infty,\qquad
\operatorname{dist}(C_t(F),\R)\ge \tfrac{|t|}{2}\|V*\rho_F\|_\infty>0.\]
\end{proposition}
\begin{proof}
First consider the general representation used here. Let $I$ be the interval with endpoints $0,t$, and choose $s_0\in\operatorname{int}I$. Since the field has spectrum $\mathbb R$, there exists a unit vector $\xi$ with $a(s_0)=\langle\xi,V(\phi(T_{s_0}F))\xi\rangle\ne0$. By strong continuity, $a(s)$ is continuous and has constant sign and absolute value bounded below by a positive constant on a closed subinterval $J\subset\operatorname{int}I$. Set $k(s)=\operatorname{dist}(s,J)$. For each integer $n$, Lemma\ \ref{lem:orbit-density} gives $h_n\in X^*$ such that $\sup_I|h_n(T_sF)-nk(s)|<1/n$. Strong symplecticity implements these translations by Weyl unitaries. On $J$ the shift tends to zero, whereas on $I\setminus J$ it tends to positive infinity. The spectral theorem and $V\in C_0$ imply that translated expectations converge to $a(s)$ and zero, respectively. Uniform boundedness and dominated convergence give
\[\langle\xi,\beta_{h_n}(C_t(F))\xi\rangle\longrightarrow \operatorname{sgn}(t)\int_J a(s)ds\ne0.\]
Consequently $C_t(F)\ne0$.

In the Fock representation the vacuum distribution is invariant under the free flow. With $G=V*\rho_F$, the translated vacuum expectation is $\int_0^t G(h(T_sF))ds$. Gaussian convolution is injective (locally divide by the nowhere-zero Gaussian in the Fourier transform of tempered distributions). For any $r\in\mathbb R$, approximate the constant function $r$ uniformly using Lemma\ \ref{lem:orbit-density}; the expectation tends to $tG(r)$. Isometry of unitary conjugation gives the lower bound, and the strong-integral estimate gives the upper bound. The distance bound follows from Theorem\ \ref{thm:infinite-cyclic}.
\end{proof}
\begin{theorem}[Main Theorem III-A: Classification by frequency measures]\label{thm:spectral}
Under \eqref{eq:positive}, $\dim Y_F<\infty$ is equivalent to finiteness of $\operatorname{supp}\nu_F$, and in the finite case
\[\dim_{\mathbb R}Y_F=2\#\operatorname{supp}\nu_F.\]
Moreover, if $F\ne0$, $t\ne0$, and $V\in C_0$ is nonzero and real,
\[ C_t(F)\in\R(X,\sigma)\quad\Longleftrightarrow\quad\#\operatorname{supp}\nu_F<\infty.\]
\end{theorem}
\begin{proof}
By the cyclic spectral theorem, $\overline{\operatorname{span}_{\mathbb C}\{L^nF\}}$ is unitarily equivalent to $L^2(\mu_F)$. Since $L$ is bounded, the spectrum is compact and polynomials are uniformly dense in continuous functions on it. Thus finite dimensionality is equivalent to finite support of the measure, and the dimension equals the number of support points. Since $L^nF=i^nB^nF$, this space is the complexification of the real cyclic space in the finite-dimensional case. Zero is not in the spectrum; symmetry yields the dimension formula. For a vector $v$ in the radical of a finite-dimensional $B$-invariant space, $\sigma(v,Bv)=0$, so \eqref{eq:positive} gives nondegeneracy. Apply Main I in finite dimensions, and Proposition\ \ref{prop:signed-nonzero} and Main II in infinite dimensions.
\end{proof}
The essential distinction is finiteness of the support of the frequency measure, rather than its classification as pure point, absolutely continuous, or singular continuous.
\begin{corollary}[Characterization by the ideal structure of cyclic subalgebras]\label{cor:ideal-spectral}
Under the hypotheses of Theorem\ \ref{thm:spectral} ($F\ne0$, $t\ne0$, nonzero real $V\in C_0$), the following are equivalent:
\begin{enumerate}
\item $C_t(F)\in\R(X,\sigma)$.
\item $\operatorname{supp}\nu_F$ is finite.
\item $\R(Y_F,\sigma)$ is of type I.
\item $\R(Y_F,\sigma)$ has a nonzero minimal closed two-sided ideal.
\end{enumerate}
In the finite-dimensional case, $L(\R(Y_F,\sigma))=\#\operatorname{supp}\nu_F+1$ and $C_t(F)$ belongs to the minimal ideal of the subalgebra.
\end{corollary}
\begin{proof}
By positive energy, the algebraic cyclic space $Y_F$ is nondegenerate even in infinite dimensions. Indeed, for a radical vector $v$, $Bv\in Y_F$ and $0=\sigma(v,Bv)\ge c\|v\|^2$. Thus \cite{BID} applies to the algebraic symplectic space without completion. Equivalence of (1) and (2) follows from Theorem\ \ref{thm:spectral}; equivalence of (2) with (3) and (4) follows from its dimension formula and \cite[Theorems 3.8, 4.5]{BID}. The chain length follows from \cite[Theorem 3.7]{BID} and the dimension formula. Membership in the minimal ideal follows from compactness in Theorem\ \ref{thm:finite-cyclic}.
\end{proof}
This corollary combines existing ideal structure theory with our classification of time integrals. Nonexistence of a minimal ideal of the full infinite-dimensional algebra alone does not imply non-membership; the translation proof of Main II is necessary. This corollary is also distinct from invariance of the full dynamics with cancellation of finitely many perturbations.

\subsection{Invariance for finitely many bounded perturbations}
Suppose the free flow is implemented by a self-adjoint $H_0$ as $\alpha_t^0=\operatorname{Ad}e^{itH_0}$. For nonzero directions $F_j$ and real $V_j\in C_0$, write
\[P=\sum_{j=1}^N V_j(\phi(F_j))=P_{\mathrm{fin}}+P_{\mathrm{inf}}\]
The subscripts fin and inf denote sums over terms with finite- and infinite-dimensional $Y_{F_j}$, respectively. The operators $H=H_0+P$ and $H_{\mathrm{fin}}=H_0+P_{\mathrm{fin}}$ are self-adjoint by bounded perturbation; denote their dynamics by $\alpha_t$ and $\alpha_t^{\mathrm{fin}}$.
\begin{theorem}[Main Theorem III-B: Invariance under bounded perturbations]\label{thm:mixed}
Assume \eqref{eq:positive} and that the free flow is implemented by a self-adjoint $H_0$ in a faithful Weyl representation strongly continuous in Hilbert norm. For all $A\in\R(X,\sigma)$ and $t\in\mathbb R$,
\begin{equation}\label{eq:mixed-distance}
 \operatorname{dist}(\alpha_t(A)-\alpha_t^{\mathrm{fin}}(A),\R(X,\sigma))
 \ge\tfrac12\|\alpha_t(A)-\alpha_t^{\mathrm{fin}}(A)\|.
\end{equation}
Moreover, for $\Gamma(t)=e^{itH}e^{-itH_0}$ and $\Gamma_{\rm fin}(t)=e^{itH_{\rm fin}}e^{-itH_0}$,
\begin{equation}\label{eq:cocycle-distance}
 \operatorname{dist}(\Gamma(t),\R)\ge\tfrac12\|\Gamma(t)-\Gamma_{\rm fin}(t)\|.
\end{equation}
At each fixed time $t$ the following are equivalent:
\begin{align}
 \alpha_t(\R)\subseteq\R\quad&\Longleftrightarrow\quad\alpha_t(\R)=\R\quad\Longleftrightarrow\quad\Gamma(t)\in\R\notag\\
 &\Longleftrightarrow\quad\Gamma(t)=\Gamma_{\rm fin}(t)\quad\Longleftrightarrow\quad e^{itH}=e^{itH_{\rm fin}}.\label{eq:fixed-time}
\end{align}
Thus the set of invariant times is a closed additive subgroup, and $\alpha_t(\R)=\R$ for all $t$ is equivalent to $P_{\mathrm{inf}}=0$. If all $V_j$ are nonzero nonnegative, this is equivalent to finiteness of the support of every $\nu_{F_j}$.
\end{theorem}
\begin{proof}
The space $Y=\sum_{j:\dim Y_{F_j}<\infty}Y_{F_j}$ is finite-dimensional, $B$-invariant, and nondegenerate (the empty sum is the zero space). By Main I and Lemma\ \ref{lem:integral-dyson}, $\Gamma_{\mathrm{fin}}(t)=e^{itH_{\mathrm{fin}}}e^{-itH_0}\in\R(Y,\sigma)$. Thus $\alpha_t^{\mathrm{fin}}$ preserves the algebra.
First take $A$ and a candidate approximant $D$ in finite-dimensional subalgebras, and choose a finite-dimensional space $E$ containing the generating directions of $\alpha_t^0(A)$ and $D$, and $Y$. Lemma\ \ref{lem:simultaneous} provides $h$ annihilating $E$ whose evaluations on all infinite-dimensional orbits are nonzero a.e. Then
\[\beta_{\rho h}(\alpha_s^0(P))\to\alpha_s^0(P_{\mathrm{fin}})\quad\text{strongly* a.e. }s.
\]
The cocycle $\Gamma(t)=e^{itH}e^{-itH_0}$ satisfies $\Gamma'(t)=i\Gamma(t)\alpha_t^0(P)$. Each translated Dyson term converges strongly to the corresponding finite-part term by continuity of products of uniformly bounded strongly convergent operators and dominated convergence. The series bound $(|t|\|P\|)^n/n!$ gives $\beta_{\rho h}(\Gamma(t))\to\Gamma_{\mathrm{fin}}(t)$ strongly. Since the limit is unitary, the adjoints also converge strongly. As $\beta_{\rho h}$ fixes $\alpha_t^0(A)$ and $\Gamma_{\mathrm{fin}}(t)$, we have $\beta_{\rho h}(\alpha_t(A)-\alpha_t^{\mathrm{fin}}(A))\to0$. Apply the same distance argument and extend to general $A$ using $\|D_t(A)-D_t(A')\|\le2\|A-A'\|$ and density of finite-dimensional subalgebras.

For the cocycle difference, choose $E$ containing the generating directions of any candidate approximant and $Y$. The same conjugations send $\Gamma-\Gamma_{\rm fin}$ strongly* to zero. Lemma\ \ref{lem:distance} bounds the distance of the difference below by half its norm, and $\Gamma_{\rm fin}\in\R$ gives \eqref{eq:cocycle-distance}.
Suppose $\alpha_t(\R)\subseteq\R$ at a fixed time $t$. By \eqref{eq:mixed-distance}, $\alpha_t(A)=\alpha_t^{\rm fin}(A)$ for all $A\in\R$. Hence $U=\Gamma_{\rm fin}(t)^*\Gamma(t)$ commutes with $\alpha_t^0(\R)=\R$. Every Weyl unitary belongs to $\R''$ by the spectral theorem for linear fields, so $U$ is invariant under the Weyl conjugations chosen above. On the other hand, strong* convergence of $\Gamma$ and invariance of $\Gamma_{\rm fin}$ give $U\to I$ under the same conjugations. Thus $U=I$, i.e. $\Gamma=\Gamma_{\rm fin}$. The same equality follows from $\Gamma\in\R$ by \eqref{eq:cocycle-distance}. It implies equality of the preserved algebra and $\Gamma\in\R$; multiplying on the right by $e^{itH_0}$ yields the last equality. This proves \eqref{eq:fixed-time}. The times when two unitary groups agree form a closed additive subgroup by the group laws and strong continuity. Agreement at all times implies $H=H_{\rm fin}$ by Stone's theorem, i.e. $P_{\rm inf}=0$. The converse is immediate. If all terms are nonzero nonnegative, their sum vanishes only if there are no such terms.
\end{proof}
\begin{remark}
Without an assumption excluding cancellation among signed potentials, the mere existence of terms in infinite-dimensional cyclic directions does not imply non-invariance. Conversely, if $P_{\mathrm{inf}}\ne0$, the preceding commutant argument and short-time difference quotient imply that some $A$ is taken outside the algebra at sufficiently small nonzero times.
\end{remark}

\begin{corollary}[Short-time cocycle distance]\label{res:auto-30}
If $P_{\rm inf}\ne0$, invariance fails at sufficiently small nonzero times. More quantitatively,
\[\lim_{t\to0}\frac{\|\Gamma(t)-\Gamma_{\rm fin}(t)\|}{|t|}=\|P_{\rm inf}\|,\qquad
 \liminf_{t\to0}\frac{\operatorname{dist}(\Gamma(t),\R)}{|t|}\ge\tfrac12\|P_{\rm inf}\|.\]
\end{corollary}
\begin{proof}
Duhamel's formula for the bounded difference gives $\|e^{itH}-e^{itH_{\rm fin}}\|\le |t|\|P_{\rm inf}\|$. On the other hand the strong integral equation for the cocycle gives $(\Gamma(t)-I)/t\to iP$ strongly, and likewise for the finite part. Thus the strong limit of the difference quotient is $iP_{\rm inf}$, and lower semicontinuity of the norm gives the reverse limiting lower bound. Apply \eqref{eq:cocycle-distance} and \eqref{eq:fixed-time}.
\end{proof}

\section{Applications to Infinite Oscillator Graphs}
\subsection{Free dynamics and implementation}
Fix a connected infinite undirected simple graph $G=(\mathcal V,\mathcal E)$ with $D=\sup_x\deg(x)<\infty$. Connectedness and local finiteness imply that $\mathcal V$ is countable. Write $d(x,y)$ for graph distance and $\Delta_G f(x)=\sum_{y\sim x}(f(x)-f(y))$. The quadratic form gives $0\le\Delta_G\le2DI$. Let $K=aI+J\Delta_G$ and define the generator on field coefficients $F=(f,p)$ by
\begin{equation}\label{eq:graph-B}
 B=\begin{pmatrix}0&-K\\m^{-1}I&0\end{pmatrix},\qquad \Omega_G=\sqrt{K/m}
\end{equation}
Indeed, the Heisenberg equations $\dot Q=P/m$, $\dot P=-KQ$ correspond to the coefficient derivative $\dot F=BF$. Since $\sigma(F,BF)=m^{-1}\|f\|^2+\langle p,Kp\rangle$, condition \eqref{eq:positive} holds.
The canonical scaling $S=\operatorname{diag}((mK)^{-1/4},(mK)^{1/4})$ is a bounded symplectic isomorphism, and
\[SBS^{-1}=\begin{pmatrix}0&-\Omega_G\\\Omega_G&0\end{pmatrix}.\]
Thus the free flow is $e^{it\Omega_G}$ on the complex Hilbert space formed by taking the components of $SF$ as real and imaginary parts. Fix its Fock representation; the flow is implemented by $H_0=d\Gamma(\Omega_G)$ (without vacuum energy). The standard Weyl representation is strongly continuous in the Hilbert topology, and boundedness of $S$ ensures the assumption. The following infinite-volume approximations are in this representation. We do not claim implementation or normal extension in arbitrary regular representations.

\begin{lemma}[Infinite dimensionality of local cyclic directions]\label{lem:graph-cyclic}
Let $J>0$. For every $x\in\mathcal V$, the cyclic space of $F_x=(\delta_x,0)$ is infinite-dimensional.
\end{lemma}
\begin{proof}
We have $B^{2n}F_x=((-K/m)^n\delta_x,0)$. It suffices to show linear independence of $\Delta_G^n\delta_x$. For each $n$ there exists $y_n$ with $d(x,y_n)=n$: finite-radius balls are finite, so distances are unbounded by connectedness and infinitude. If $k<n$, then $(\Delta_G^k\delta_x)(y_n)=0$. For $k=n$, every step must move to an adjacent vertex, so
\[ (\Delta_G^n\delta_x)(y_n)=(-1)^n N_n(x,y_n)\ne0,\]
where $N_n$ counts shortest paths. Evaluate a finite linear combination at $y_n$ corresponding to the highest degree $n$ and use descending induction. This proves linear independence. Since $K$ is a linear polynomial in $\Delta_G$ with $J\ne0$, the vectors $K^n\delta_x$ are also linearly independent.
\end{proof}
\begin{corollary}[Obstruction for finite perturbation regions]\label{cor:finite-site}
Let $J>0$, $g\ne0$, and $V\in C_0$ be real and nonzero. For any nonempty finite $M\Subset\mathcal V$, the dynamics of $H_0+g\sum_{x\in M}V(Q_x)$ does not preserve $\R_2$ at all times. Moreover, for its interaction-picture evolution $\gamma^M_t=\operatorname{Ad}(e^{it(H_0+g\sum_M V(Q_x))}e^{-itH_0})$,
\[\operatorname{dist}(\gamma^M_t(A)-A,\R_2)\ge\tfrac12\|\gamma^M_t(A)-A\|\qquad(A\in\R_2).\]
\end{corollary}
\begin{proof}
All local directions have infinite-dimensional cyclic spaces, so Main III-B applies. The finite-site perturbation sum is nonzero: its commutator with a resolvent of $P_x$ cancels all terms at other sites, and $[V(Q_x),(i\lambda-P_x)^{-1}]\ne0$. Indeed, a zero commutator would imply that $V(Q_x)$ commutes with every spectral function of $P_x$ and hence is invariant under position translations. For the distance formula apply Main III-B to $\alpha^0_{-t}(A)$.
\end{proof}

\subsection{Spectral measures and quasi-locality on periodic lattices}
For $\mathcal V=\mathbb Z^d$, lattice Fourier transformation turns $K$ into multiplication by $k(\theta)=a+2J\sum_{j=1}^d(1-\cos\theta_j)$. The frequency measure of $F_x$ in the energy inner product is
\[\nu_{F_x}(A)=\frac1{m(2\pi)^d}\int_{[-\pi,\pi]^d}\mathbf 1_A\left(\sqrt{k(\theta)/m}\right)d\theta.\]
For $J>0$ its support is $[\sqrt{a/m},\sqrt{(a+4dJ)/m}]$, while for $J=0$ it is a singleton. Lemma\ \ref{lem:graph-cyclic} for general graphs does not rely on periodicity.
\begin{lemma}[Non-preservation of finite support by the free lattice flow]\label{lem:lattice-local}
Let $F_0=(\delta_0,0)$.
On the periodic lattice with $J>0$, if $t\ne0$, then $T_tF_0\notin X_0$. Hence $\alpha_t^0(\R_0)\not\subset\R_0$.
\end{lemma}
\begin{proof}
The Fourier transform of the first component is $\cos(t\sqrt{k(\theta)/m})$. Finite support would imply a trigonometric polynomial. Set $\theta_2=\cdots=\theta_d=0$ and $w=e^{i\theta_1}$. The cosine power series defines $\cos(t\sqrt{(a+2J-J(w+w^{-1}))/m})$ holomorphically on $\mathbb C\setminus\{0\}$. By the identity theorem it would agree with a Laurent polynomial, but along real $w\to+\infty$, $\cosh(|t|\sqrt{(J(w+w^{-1})-a-2J)/m})$ grows faster than any polynomial. This contradiction proves the assertion via Lemma\ \ref{lem:local-membership}.
\end{proof}
For general graphs we do not assert non-preservation of finite support at every nonzero time. The free flow preserves $\R_2$ and $\R_1$, the latter also following from the weighted column-sum estimates in the next section.

\section{Thermodynamic Limits and Lieb--Robinson Bounds}
\subsection{Weighted row- and column-sum norms}
For a block matrix $A=(A_{xy})$, use the Euclidean operator norm on $\mathbb R^2$ for its blocks. For $\mu\ge0$ define
\[\|A\|_\mu=\max\left\{\sup_x\sum_y e^{\mu d(x,y)}\|A_{xy}\|,\ \sup_y\sum_x e^{\mu d(x,y)}\|A_{xy}\|\right\}.\]
This norm is submultiplicative, and matrices with finite norm are bounded on $\ell^2$ (Appendix~\ref{app:lr}). For $B$,
\begin{equation}\label{eq:weighted-b}
 \|B\|_\mu\le b_\mu:=\max\{m^{-1},a+JD\}+JD e^\mu,
 \qquad\|T_t\|_\mu\le e^{b_\mu|t|}.
\end{equation}
The proof is in Appendix~\ref{app:lr}. The same estimates hold for the free-boundary $B_\Lambda$ extended by zero outside the region. The distance is always that of the original graph. The flow $T_t^\Lambda=e^{tB_\Lambda}$ is the identity outside the region.
Set $G_{r,x}=T_rF_x$, $k_{r,s}(x,y)=|\sigma(G_{r,x},G_{s,y})|$. Symplectic invariance gives $k_{r,s}(x,y)=|\sigma(F_x,T_{s-r}F_y)|$. Hence for $|r|,|s|\le T$,
\begin{equation}\label{eq:weighted-k}
 \|k_{r,s}\|_\mu\le C:=e^{2Tb_\mu}.
\end{equation}
For general $F\in\ell^1$,
\begin{equation}\label{eq:initial-kernel}
 |\sigma(F,G_{r,x})|\le\sum_y\|F_y\|\|(T_r)_{yx}\|.
\end{equation}
These estimates also hold for $T^\Lambda$. In particular, polynomial volume growth is not assumed. The important point is to use the weighted row sums themselves, rather than simply summing pointwise estimates $e^{-\mu d(x,y)}$.

\subsection{Commutator estimates in the time-dependent interaction picture}
Assume $V$ satisfies \eqref{eq:V-moments}. Let $V_{r,x}=V(\phi(G_{r,x}))$ and $K_M(r)=\sum_{x\in M}V_{r,x}$ (not to be confused with the quadratic potential matrix $K$), with $M$ finite. For $0\le s\le t\le T$, define
\begin{equation}\label{eq:propagator}
 \partial_tU_M(t,s)=igU_M(t,s)K_M(t),\qquad U_M(s,s)=I,
 \qquad\gamma^M_{t,s}=\operatorname{Ad}U_M(t,s)
\end{equation}
Since $K_M$ is a strongly continuous bounded self-adjoint family, the propagator is constructed by the Dyson series and is strongly differentiable. The composition law is $U_M(t,s)=U_M(r,s)U_M(t,r)$, hence $\gamma^M_{t,s}=\gamma^M_{r,s}\circ\gamma^M_{t,r}$. Derivatives in the upper and lower endpoints are
\begin{align}
 \partial_t\gamma^M_{t,s}(A)&=ig\gamma^M_{t,s}([K_M(t),A]),\\
 \partial_s\gamma^M_{t,s}(A)&=-ig[K_M(s),\gamma^M_{t,s}(A)].\label{eq:lower-end}
\end{align}
The lower-endpoint derivative follows from the composition law. For negative time use the same estimates with $K_M(r)$ replaced by $K_M(-r)$ and $g$ by $-g$. With the fixed infinite harmonic flow, $U_M(t,0)=e^{it(H_0+g\sum_M V(Q_x))}e^{-itH_0}$.
\begin{lemma}[Integral commutator inequality]\label{lem:comm-integral}
For any $H\in X$ and $D_1\in\mathcal B(\mathcal H)$, put $c_{D_1}(t,s;H)=\|[\gamma^M_{t,s}(W(H)),D_1]\|$. Then
\begin{align}
 c_{D_1}(t,s;H)&\le\|[W(H),D_1]\|\notag\\
 &\quad+\frac{|g|}{2\pi}\int_s^t dr\sum_{x\in M}\int_{\mathbb R}du\,|u\widehat V(u)|\notag\\[-2pt]
 &\hspace{34mm}\times |\sigma(H,G_{r,x})|c_{D_1}(r,s;uG_{r,x}).\label{eq:lr-iterate}
\end{align}
\end{lemma}
The proof is given in Appendix~\ref{app:lr}.
\begin{proposition}[Weighted Lieb--Robinson estimate]\label{prop:weighted-lr}
Let $|a_1|,|b_1|\le T$ and $u,v\in\mathbb R$. With $C=e^{2Tb_\mu}$ from \eqref{eq:weighted-k} and $c_T=|g|M_2C$,
\begin{align}
 \sum_y e^{\mu d(x,y)}\|[\gamma^M_{t,s}(W(uG_{a_1,x})),W(vG_{b_1,y})]\|
 \le |uv|C e^{c_T(t-s)}.\label{eq:weighted-weyl}
\end{align}
In particular, a pointwise exponential decay estimate follows. Furthermore, for any $F\in X_1$ and $L\subset\mathcal V$,
\begin{align}
 &\sum_{x\in L}\|[\gamma^M_{t,s}(W(vF)),W(uG_{b_1,x})]\|\notag\\
 &\qquad\le |uv|C e^{c_T(t-s)}\sum_y\|F_y\|e^{-\mu d(y,L)}.\label{eq:tail-weyl}
\end{align}
The distance to the empty set is $+\infty$, and the right-hand side is zero for the empty set. Constants are independent of $M$ and the same estimates hold for free-boundary $T^\Lambda$.
\end{proposition}
The proof is given in Appendix~\ref{app:lr}.
\begin{corollary}[Commutators of resolvents and potentials]\label{cor:tail-resolvent}
If $F\in X_1$ and $\lambda\ne0$, then
\begin{align}
 \sum_{x\in L}\|[V_{b_1,x},\gamma^M_{t,s}(R(\lambda,F))]\|
 \le\frac{M_1C}{|\lambda|^2}e^{c_T(t-s)}\sum_y\|F_y\|e^{-\mu d(y,L)}.\label{eq:tail-resolvent}
\end{align}
\end{corollary}
The proof is given in Appendix~\ref{app:lr}.

\subsection{Norm limits of finite perturbation approximations}
\begin{proposition}[Volume-uniform Cauchy estimate]\label{prop:normlimit}
Let $F\in X_1$, $\lambda\ne0$. Relative to the fixed infinite harmonic dynamics, for $M\subset M'$,
\begin{align}
 &\|\gamma^{M'}_{t,0}(R(\lambda,F))-\gamma^M_{t,0}(R(\lambda,F))\|\notag\\
 &\quad\le\frac{|gt|M_1C}{|\lambda|^2}e^{c_T|t|}\sum_y\|F_y\|e^{-\mu d(y,M^c)},\qquad |t|\le T.\label{eq:cauchy}
\end{align}
where $\mu>0$ is arbitrary and fixed. Hence as $M\uparrow\mathcal V$ the norm limit $\gamma_t(R(\lambda,F))$ exists, uniformly on compact time intervals. The same estimate holds when comparing perturbation regions with a fixed finite free-boundary flow.
\end{proposition}
\begin{proof}
For $t\ge0$, put $\Psi(r)=\gamma^{M'}_{r,0}(\gamma^M_{t,r}(A))$. The endpoint derivatives and composition law give
\[\Psi'(r)=ig\gamma^{M'}_{r,0}([K_{M'}(r)-K_M(r),\gamma^M_{t,r}(A)]).\]
Consequently,
\[\|\gamma^{M'}_{t,0}(A)-\gamma^M_{t,0}(A)\|\le |g|\int_0^t\sum_{x\in M'\setminus M}\|[V_{r,x},\gamma^M_{t,r}(A)]\|dr.\]
Applying \eqref{eq:tail-resolvent} gives \eqref{eq:cauchy}. As $M\uparrow\mathcal V$, $d(y,M^c)\to\infty$ for each fixed $y$ (finite-radius balls are finite). Since $F\in\ell^1$, dominated convergence for the sum applies. For $t<0$ reverse the time direction.
\end{proof}
By polynomials in finitely many generators and norm density, $\gamma_t$ is a unital isometric $*$-homomorphism from $\R_1$ into $\mathcal B(\mathcal H)$. Similarly $\alpha_t=\gamma_t\circ\alpha_t^0$ is a unital isometric $*$-homomorphism from $\R_1$ into $\mathcal B(\mathcal H)$. For $J>0$ its image need not lie in $\R_1$, so we do not call these maps an automorphism group of $\R_1$. Nor do we use norm approximation of resolvents of $\R_1$ directions by finitely supported directions.

\subsection{Double commutators and short-time nontriviality}
\begin{lemma}[Uniform double-commutator estimate]\label{lem:double}
Set $R_F=R(\lambda,F)$. For any $r,s$,
\begin{align}
 &\|[V_{r,y},[V_{s,x},R_F]]\|\notag\\
 &\le\frac{M_1M_2}{|\lambda|^2}|\sigma(G_{s,x},F)|\,|\sigma(G_{r,y},G_{s,x})|\notag\\
 &\quad+\frac{2M_1^2}{|\lambda|^3}|\sigma(G_{s,x},F)|\,|\sigma(G_{r,y},F)|.\label{eq:double}
\end{align}
\end{lemma}
The proof is given in Appendix~\ref{app:lr}.
\begin{proposition}[Volume-uniform short-time expansion]\label{prop:short}
Let $F\in X_1$ and define \[L_F=\sup_{|s|\le T}\sum_x|\sigma(G_{s,x},F)|,\qquad L_0=\sup_{|r|,|s|\le T,x}\sum_y|\sigma(G_{r,y},G_{s,x})|.\] These are finite, and
\[ D_F=\frac{M_1M_2}{|\lambda|^2}L_F L_0+\frac{2M_1^2}{|\lambda|^3}L_F^2<\infty.\]
for $t\in[-T,T]$, uniformly over finite $M$,
\begin{align}
 \gamma^M_{t,0}(R_F)-R_F &=ig\int_0^t\sum_{x\in M}[V_{s,x},R_F]ds+E_M(t),\notag\\
 \|E_M(t)\|&\le\tfrac12 g^2 D_F t^2.\label{eq:remainder}
\end{align}
\end{proposition}
\begin{proof}
Finiteness of $L_F,L_0$ follows from \eqref{eq:weighted-k} and \eqref{eq:initial-kernel}. Apply the integral equation from \eqref{eq:propagator} to fixed $A$, then apply it again to $\gamma^M_{s,0}([K_M(s),A])$ therein. The remainder is
\[-g^2\int_0^t ds\int_0^s dr\,\gamma^M_{r,0}([K_M(r),[K_M(s),A]])\]
Summing Lemma\ \ref{lem:double} over $x,y$ and using isometry of unitary conjugation proves the assertion.
\end{proof}
Let $A=R(\lambda,(0,\delta_o))$. By the single-commutator bound $M_1|\sigma(G_{s,x},F)|/|\lambda|^2$ and weighted column and row sums, the infinite sum over $x$ converges in norm uniformly on compact time intervals (the tail outside finite-radius balls is exponentially bounded). Each term is strongly continuous, hence so is the sum. At $s=0$ all terms except $x=o$ vanish. Thus \eqref{eq:remainder} and Proposition\ \ref{prop:normlimit} give
\begin{equation}\label{eq:shortderivative}
 \operatorname*{s-lim}_{t\to0}\frac{\gamma_t(A)-A}{t}=ig[V(Q_o),A].
\end{equation}
If $g\ne0,V\ne0$, the right-hand side is nonzero by the argument of Corollary\ \ref{cor:finite-site}. Consequently there exists $\varepsilon>0$ such that $\gamma_t(A)-A\ne0$ for $0<|t|<\varepsilon$.

\subsection{Consistency with free-boundary finite volumes}
\begin{lemma}[Convergence of free-boundary propagation]\label{lem:boundary}
Let $B_\Lambda$ be the free generator on the finite induced subgraph (zero outside it). For $p=1,2$ and $F\in\ell^p$,
\[\sup_{|t|\le T}\|T_t^\Lambda F-T_t F\|_p\longrightarrow0.\]
\end{lemma}
\begin{proof}
For finitely supported $F$, $B_\Lambda F=BF$ once $\Lambda$ contains its support and all neighboring vertices. Equation \eqref{eq:weighted-b} at $\mu=0$ provides uniform operator norm bounds on $\ell^1$ and $\ell^2$. By density, $B_\Lambda\to B$ strongly, as do powers of any fixed order. Uniform domination of the exponential series gives the conclusion.
\end{proof}
\begin{proposition}[Strong* limit with free boundaries]\label{prop:freeboundary}
Let $F\in X_1$, $\lambda\ne0$, and let $\alpha_t^\Lambda$ be the finite-volume dynamics of \eqref{eq:main-H}, acting identically outside the region. In the Fock representation of the fixed infinite harmonic flow,
\[\operatorname*{s^*-lim}_{\Lambda\uparrow\mathcal V}\alpha_t^\Lambda(R(\lambda,F))=\gamma_t(R(\lambda,T_tF)).\]
\end{proposition}
\begin{proof}
The finite-volume free flow $T_t^\Lambda$ can be implemented using the finite-volume Schr\"odinger representation and its multiplicity space. For $M\subset\Lambda$ let $\gamma^{\Lambda,M}_{t,s}$ denote conjugation by the propagator for the $M$ perturbation in the interaction picture of $T^\Lambda$. The full finite-volume dynamics is $\alpha_t^\Lambda=\gamma^{\Lambda,\Lambda}_{t,0}\circ\alpha_t^{0,\Lambda}$. First fix finite $M$. Lemma\ \ref{lem:boundary}, strong* continuity of resolvents, and $C_0$ functional calculus yield
\[V(\phi(T_r^\Lambda F_x))\to V(\phi(T_r F_x))\quad\text{strongly*}\quad(x\in M).
\]
Since $M$ is fixed, dominated convergence applies to each term of the Dyson series and the propagator converges strongly*. Setting $F_\Lambda=T_t^\Lambda F$, $F_\infty=T_tF$, we have $R(\lambda,F_\Lambda)\to R(\lambda,F_\infty)$ strongly*, whence
\[\gamma^{\Lambda,M}_{t,0}(R(\lambda,F_\Lambda))\to\gamma^M_{t,0}(R(\lambda,F_\infty))\quad\text{strongly*}.
\]
Estimate the remaining two tails using \eqref{eq:cauchy}. The sum on the right-hand side for the finite-boundary approximation is bounded by
\[\sum_y\|(F_\Lambda)_y\|e^{-\mu d(y,M^c)}\le\|F_\Lambda-F_\infty\|_1+\sum_y\|(F_\infty)_y\|e^{-\mu d(y,M^c)}.\]
The first term tends to zero as $\Lambda\uparrow\mathcal V$, the second as $M\uparrow\mathcal V$. The infinite-boundary tail is bounded by the second term as well. Thus by first increasing $\Lambda$ and then $M$, both tails can be made arbitrarily small on any vector. The same holds for adjoints. Variation of the input direction is used only in $\ell^1$ estimates, not via any assumption of norm continuity of resolvents.
\end{proof}

\subsection{Periodic boundaries and independence of the thermodynamic limit}
\begin{proposition}[Periodic-boundary consistency]\label{prop:periodicboundary}
Under the assumptions of Proposition~\ref{prop:freeboundary}, suppose the graph is the nearest-neighbor lattice $\mathbb Z^d$. Let $\Lambda_L=[-L,L]^d\cap\mathbb Z^d$, $L\ge1$, and let $\alpha^{\mathrm{per},L}_t$ be the dynamics of \eqref{eq:main-H} with the edges of the discrete torus of side $2L+1$, acting identically outside $\Lambda_L$. For every $A\in\R_1$ and $t\in\mathbb R$,
\[
\operatorname*{s^*-lim}_{L\to\infty}\alpha^{\mathrm{per},L}_t(A)=\alpha_t(A)=\operatorname*{s^*-lim}_{L\to\infty}\alpha^{\Lambda_L}_t(A).
\]
The convergence is uniform on compact time intervals in the strong* topology (on each fixed vector).
\end{proposition}
\begin{proof}
Write $B_L$ for the periodic harmonic generator extended by zero outside $\Lambda_L$, and $T^L_t=e^{tB_L}$. For a finitely supported direction $F$, $B_LF=BF$ for all sufficiently large $L$, since its support and nearest neighbors then lie in the interior. The degree bound $2d$ gives uniform operator bounds on both $\ell^1$ and $\ell^2$. Density and the uniformly dominated exponential series, as in Lemma~\ref{lem:boundary}, imply
\[\sup_{|t|\le T}\|T_t^LF-T_tF\|_p\to0,\qquad p=1,2.\]
On the torus use the metric $d_L(x,y)=\sum_{j=1}^d\min\{|x_j-y_j|,2L+1-|x_j-y_j|\}$. Each periodic edge has length one. Thus the weighted row and column estimates \eqref{eq:weighted-b}--\eqref{eq:weighted-k} hold on the torus with $D=2d$, uniformly in $L$. The proofs of Proposition~\ref{prop:weighted-lr} and Proposition~\ref{prop:normlimit} use only these estimates and the triangle inequality for the metric, and hence apply with $d_L$. Directions outside the torus do not contribute to the symplectic pairings with its evolved local fields.

Fix $R\ge1$, put $M=\Lambda_R$, and take $L>R$. For $F\in X_1$, set $F_L(t)=T_t^LF$ and $F_\infty(t)=T_tF$. The finite-volume perturbation tail is bounded by a constant depending only on $T,\mu,\lambda,g,V$ times
\[
\sum_{y\in\Lambda_L}\|(F_L(t))_y\|e^{-\mu d_L(y,\Lambda_L\setminus M)}.
\]
For $y\in M$, every torus path from $y$ to the complement of $M$ must first leave $M$ along an ordinary lattice edge, since $M$ lies strictly inside $\Lambda_L$. Therefore $d_L(y,\Lambda_L\setminus M)=d(y,M^c)$; the equality also holds for $y\in\Lambda_L\setminus M$, where both distances vanish. The displayed sum is consequently bounded by
\[\|F_L(t)-F_\infty(t)\|_1+\sum_{y\in\mathbb Z^d}\|(F_\infty(t))_y\|e^{-\mu d(y,M^c)}.\]
The first term tends uniformly to zero as $L\to\infty$. The second tends uniformly to zero as $R\to\infty$: the set $\{T_tF:|t|\le T\}$ is compact in $\ell^1$, and the weighted sums are seminorms bounded by the $\ell^1$ norm, converging pointwise to zero by dominated convergence. A finite norm net in this compact set gives uniform convergence. The same second term bounds the infinite-volume perturbation tail.

For fixed $M$, the local potentials in the periodic interaction picture converge strongly*, uniformly for $|t|\le T$, by the strong continuity of the Weyl representation and $C_0$ functional calculus. The Dyson series converges strongly* uniformly on that interval: each fixed-order integral converges by dominated convergence, and its norm is bounded by $(|g|T|M|\|V\|_\infty)^n/n!$. The adjoints obey the same estimates. Together with uniform strong* convergence of $R(\lambda,F_L(t))$, this gives the fixed-$M$ comparison. Taking first $L\to\infty$ and then $R\to\infty$ proves the periodic assertion for generators. The free-boundary proof in Proposition~\ref{prop:freeboundary} is uniform by the same compactness argument and Dyson estimates. Products and linear combinations preserve uniform strong* convergence on compact time intervals here: the limiting operator families are strongly* continuous and uniformly bounded, so their values on each fixed vector form compact sets. Norm density and contractivity extend the result to every $A\in\R_1$.
\end{proof}

\begin{theorem}[Main Theorem IV: Non-invariance on general infinite graphs]\label{thm:graphmain}
Let $J>0$, $g\ne0$, and suppose the nonzero real $V\in C_0$ satisfies \eqref{eq:V-moments}. Finite perturbation approximations with the fixed infinite harmonic flow have norm limits on $\R_1$, and free-boundary finite-volume strong* limits agree with them. However, for every vertex $o$, $\lambda\ne0$, and $A=R(\lambda,(0,\delta_o))$, there exists $\varepsilon>0$ such that for $0<|t|<\varepsilon$,
\begin{align}
 \operatorname{dist}(\gamma_t(A)-A,\R_2)&\ge\tfrac12\|\gamma_t(A)-A\|>0,\notag\\
 \alpha_t(\alpha_{-t}^0(A))&=\gamma_t(A)\notin\R_2.\label{eq:noninvariance}
\end{align}
Moreover, reducing $\varepsilon$ if necessary, even for the fixed local observable $A$ itself,
\begin{equation}\label{eq:local-witness}
 \operatorname{dist}(\alpha_t(A),\R_2)\ge\tfrac12\|\alpha_t(A)-\alpha_t^0(A)\|>0
 \qquad(0<|t|<\varepsilon)
\end{equation}
holds. Thus no automorphism group on $\R_2$ consistent with this limit exists, nor on $\R_0$ or $\R_1$. The free-boundary finite-volume approximations do not converge in norm on this local input.
\end{theorem}
\begin{proof}
The limits follow from Propositions\ \ref{prop:normlimit} and \ref{prop:freeboundary}. The distance estimate of Corollary\ \ref{cor:finite-site} passes to the norm limit because distance is 1-Lipschitz. Equation \eqref{eq:shortderivative} implies nonzero difference at sufficiently small nonzero times. That $\alpha_{-t}^0(A)\in\R_1$ follows from \eqref{eq:weighted-b}. Since $A\in\R_2$, membership of $\gamma_t(A)$ would imply membership of the difference, a contradiction. For the fixed local input, set $F=(0,\delta_o)$, $F_t=T_tF$, $A_t^0=R(\lambda,F_t)$. By \eqref{eq:weighted-b}, $F_t$ is bounded in $\ell^1$ and satisfies $\sum_y e^{\mu d(o,y)}\|(F_t)_y\|\le e^{b_\mu |t|}$. The remainder constants $D_{F_t}$ of Proposition\ \ref{prop:short} are uniformly bounded for $|t|\le T$. We have $R(\lambda,F_t)\to A$ strongly* and $V_{s,x}\to V(Q_x)$ strongly*. By \eqref{eq:initial-kernel} and the preceding weighted localization, the tail of the sum of single commutators over $d(o,x)>R$ is bounded uniformly for $|s|\le |t|$ by a constant times $e^{-\mu R}$. Using strong continuity on finitely many sites and the uniform tail estimate on the rest yields
\[\operatorname*{s-lim}_{t\to0}\frac{\alpha_t(A)-\alpha_t^0(A)}{t}
 =\operatorname*{s-lim}_{t\to0}\frac{\gamma_t(A_t^0)-A_t^0}{t}
 =ig[V(Q_o),A]\ne0.\]
At each fixed $t$, apply the finite-perturbation distance estimate to $A_t^0$ and take the norm limit to obtain $\operatorname{dist}(\gamma_t(A_t^0)-A_t^0,\R_2)\ge\|\gamma_t(A_t^0)-A_t^0\|/2$. Since $A_t^0\in\R_2$, the left-hand side equals $\operatorname{dist}(\alpha_t(A),\R_2)$. This proves \eqref{eq:local-witness}. Each free-boundary finite-volume image belongs to $\R_2$ by Corollary\ \ref{thm:finite-invariance}, whereas the strong* limit does not, excluding norm convergence.
\end{proof}
\begin{corollary}[Boundary-independent non-invariance]\label{res:auto-44} Under the lattice assumptions of Proposition~\ref{prop:periodicboundary}, the local input in Theorem~\ref{thm:graphmain} has the same non-invariant strong* limit for periodic boundaries. In particular the periodic approximations cannot converge in norm, since each finite-volume image belongs to $\R_2$. \end{corollary}

\begin{remark}
This does not assert existence of strong* limits for all $\ell^2$ directions, nor norm convergence of free-boundary approximations. The convergence topologies for the interaction picture and the actual free-boundary Hamiltonian approximations must be distinguished.
\end{remark}

\section{Obstructions in Uncoupled Anharmonic Crystals}
\subsection{One-site nonlinear corrections and domains}
Let $J=0$, $\omega=\sqrt{a/m}$, $h_0=P^2/(2m)+aQ^2/2$, and $h=h_0+gV(Q)$. In this section we do not require the Fourier condition; assume real $V\in C_0\cap C^1$ and $V'\in L^\infty$. For the short-time argument we assume evenness, and remove this assumption again in the final all-time classification.
\begin{lemma}[Form domain and commutator forms]\label{lem:formdomain}
Set $\mathscr D=D(h)=D(h_0)$, $\mathscr Q=D(h_0^{1/2})=D(P)\cap D(Q)$. The group $e^{ith}$ preserves both spaces and is strongly continuous in their graph and form norms, respectively. With inner products linear in the second variable, define the commutator form for $A=uQ+vP$ by
\[\mathfrak c_{h,A}(\psi,\eta)=\langle h\psi,A\eta\rangle-\langle A\psi,h\eta\rangle\qquad(\psi,\eta\in\mathscr D)\]
Then
\[\mathfrak c_{h,Q}(\psi,\eta)=-\frac i m\langle\psi,P\eta\rangle,\qquad
 \mathfrak c_{h,P}(\psi,\eta)=i\langle\psi,(aQ+gV'(Q))\eta\rangle.\]
\end{lemma}
\begin{proof}
By Kato--Rellich \cite[Theorem X.12]{RS2}, $D(h)=D(h_0)$. Taking $c=|g|\|V\|_\infty+1$ gives $h_0+I\le h+cI\le h_0+(2|g|\|V\|_\infty+1)I$ in the form sense. Hence $D((h+c)^{1/2})=\mathscr Q$ and its form norm is equivalent to the square root of $\|\psi\|^2+\|P\psi\|^2+\|Q\psi\|^2$. By the spectral theorem, $e^{ith}$ preserves $D(h)$ and $D((h+c)^{1/2})$, and continuity in the respective norms follows. For example, $(h+c)^{1/2}(e^{ith}-I)\psi=(e^{ith}-I)(h+c)^{1/2}\psi\to0$.
On Schwartz space, integration by parts, $[Q,P]=iI$, and $[V(Q),P]=iV'(Q)$ give the commutator forms. Because no higher differentiability of $V$ is assumed, this calculation does not separately require $hA\eta$ or $Ah\eta$ to exist. Schwartz space is a core for $h_0$, hence for $h$ by bounded perturbation. Since the actions of $P,Q$ are continuous in the graph norm of $h$, the formulas extend to $\mathscr D$.
\end{proof}
\begin{lemma}[Duhamel formulas for Heisenberg fields]\label{lem:bounded-correction}
As self-adjoint operators,
\begin{align}
 P(t):=e^{ith}Pe^{-ith}&=P\cos\omega t-m\omega Q\sin\omega t+B_t^{P},\label{eq:P-correction}\\
 Q(t):=e^{ith}Qe^{-ith}&=Q\cos\omega t+\frac{P}{m\omega}\sin\omega t+B_t^{Q},\label{eq:Q-correction}\\
 B_t^{P}&=-g\int_0^t\cos(\omega(t-s))e^{ish}V'(Q)e^{-ish}ds,\notag\\
 B_t^{Q}&=-\frac g{m\omega}\int_0^t\sin(\omega(t-s))e^{ish}V'(Q)e^{-ish}ds.\notag
\end{align}
The linear parts are interpreted as self-adjoint free fields. The corrections are bounded self-adjoint with $\|B_t^{P}\|\le|gt|\|V'\|_\infty$, $\|B_t^{Q}\|\le |gt|\|V'\|_\infty/(m\omega)$. Moreover $B_t^P/t\to-gV'(Q)$ strongly.
\end{lemma}
\begin{proof}
Take a linear field $A(s)=u(s)Q+v(s)P$ with real $C^1$ coefficients and $\psi,\eta\in\mathscr D$. Put $\psi_s=e^{-ish}\psi$, $\eta_s=e^{-ish}\eta$, and $G(s)=\langle\psi_s,A(s)\eta_s\rangle$. Decompose the difference as
\begin{align*}
 G(s+\delta)-G(s)={}&\langle\psi_{s+\delta}-\psi_s,A(s+\delta)\eta_{s+\delta}\rangle\\
 &+\langle\psi_s,(A(s+\delta)-A(s))\eta_{s+\delta}\rangle\\
 &+\langle A(s)\psi_s,\eta_{s+\delta}-\eta_s\rangle
\end{align*}
using symmetry of $A(s)$ in the third term. Since $\psi_s,\eta_s$ are differentiable in Hilbert norm and continuous in form norm, the difference quotient gives
\[G'(s)=i\mathfrak c_{h,A(s)}(\psi_s,\eta_s)+\langle\psi_s,A'(s)\eta_s\rangle.\]
Each term is continuous; we have not required $A(s)\eta_s\in D(h)$. Choosing $A(s)=\alpha_{t-s}^0(P)=P\cos(\omega(t-s))-m\omega Q\sin(\omega(t-s))$, the free parts of the commutator form and $A'$ cancel, leaving matrix elements of $-g\cos(\omega(t-s))V'(Q)$. Integrating from $0$ to $t$ gives \eqref{eq:P-correction} on $\mathscr D$. Taking $A(s)=\alpha_{t-s}^0(Q)$ gives \eqref{eq:Q-correction} similarly.
The strong integrals defining $B_t^P,B_t^Q$ are bounded self-adjoint, with the stated norm estimates from their integral formulas. Equality as self-adjoint operators follows from a common core. Since $\mathscr S\subset\mathscr D\subset D(P)\cap D(Q)$, $\mathscr D$ is a core for $P,Q$, and since $e^{ith}$ and $e^{ith_0}$ preserve $\mathscr D$, it is a core for their conjugates. Bounded perturbation preserves the core. Taking closures yields the equalities. Finally, substitute $s=tu$ in the strong integral for $B_t^P/t$ and use $e^{ituh}V'(Q)e^{-ituh}\to V'(Q)$ strongly and uniform boundedness.
\end{proof}
The same argument holds for any real linear field $uQ+vP$. In particular its evolution is the sum of the free linear field and $uB_t^Q+vB_t^P$, and the equality on a common core gives equality as self-adjoint operators.

For later use set $K_t=|gt|\|V'\|_\infty\sqrt{1+(m\omega)^{-2}}$. Then $\|uB_t^Q+vB_t^P\|\le K_t\sqrt{u^2+v^2}$.

\subsection{Invariance of the \texorpdfstring{$\ell^1$}{ell1} algebra}
\begin{proposition}[$\ell^1$ dynamics of uncoupled oscillators]\label{prop:l1preserve}
If $V\in C_0\cap C^1$ with bounded $V'$, the uncoupled oscillator dynamics ($J=0$) defines an automorphism group of $\R_1$. Evenness is not required. The limit is the point-norm limit of approximations fixing the harmonic dynamics of all sites and increasing only the anharmonic perturbation region.
\end{proposition}
\begin{proof}
Let $F=(f,p)\in X_1$. Denote by $\alpha_t^M$ the $M$-perturbed dynamics with the free flow fixed on all sites. By Lemma\ \ref{lem:bounded-correction}, the finite-site tensor product decomposition, and bounded perturbation,
\[\alpha_t^M(R(\lambda,F))=(i\lambda-\phi(T_tF)-D_{t,M}(F))^{-1},\qquad D_{t,M}(F)=\sum_{x\in M}(f_x B_{t,x}^Q+p_xB_{t,x}^P).\]
This formula follows from the finite-site Stone--von Neumann decomposition. The exterior free field belongs to a strongly commuting tensor factor, and the equality of sums follows from the finite-site equality and the spectral theorem. The corrections $D_{t,M}$ converge absolutely in norm by $F\in\ell^1$ and the bounds on corrections. The resolvent identity gives
\[\|\alpha_t^M(R(\lambda,F))-\alpha_t^{M'}(R(\lambda,F))\|\le|\lambda|^{-2}\|D_{t,M}(F)-D_{t,M'}(F)\|.\]
For $J=0$ every nonzero direction has a two-dimensional cyclic space, and finite-site perturbation cocycles belong to the finite-site subalgebra (Main I and Lemma\ \ref{lem:integral-dyson}). The full free flow preserves $X_1$, so every $\alpha_t^M$ is an automorphism group of $\R_1$. Norm convergence on generators extends to the whole algebra by polynomials and density. Denoting the limit by $\alpha_t$, isometry yields $\alpha_t^M(\alpha_s^M(A))\to\alpha_t(\alpha_s(A))$, hence the group law and inverse at negative time.
\end{proof}
\begin{remark}
Approximations acting identically outside the finite-volume Hamiltonian also cut off the harmonic part. In this case norm convergence of $R(\lambda,T_t^\Lambda F)$ is not guaranteed even for $F\in X_1$. The point-norm limit of Proposition\ \ref{prop:l1preserve} concerns the fixed infinite harmonic flow. Strong* consistency with free-boundary approximations is shown below using the product representation. Existence of an automorphism group must also be distinguished from point-norm continuity in time.
\end{remark}

\subsection{Strong resolvent limits in the product representation}
Henceforth assume $V$ is nonzero and even and $g\ne0$. Let $\Omega_0$ be the normalized free one-site harmonic vacuum and $\mathcal H=\bigotimes_{x\in\mathcal V}^{\Omega_0}L^2(\mathbb R)$ the incomplete infinite tensor product, which coincides with the free Fock representation for $J=0$. Parity commutes with $h$ and changes the signs of $Q,P,Q(t),P(t),B_t^Q,B_t^P$. Hence all their vacuum expectations vanish. Enumerate $\mathcal V$ by $\mathbb N$.
\begin{lemma}[Infinite sums of centered independent observables]\label{lem:tensor}
In a product representation with self-adjoint $D_x$ and normalized reference vectors $\Omega_x\in D(D_x)$, suppose $\langle\Omega_x,D_x\Omega_x\rangle=0$ and $\sum_x\|D_x\Omega_x\|^2<\infty$. Then $\bigotimes_x e^{iuD_x}$ defines a strongly continuous unitary group whose generator $A$ is the strong resolvent limit of the finite sums $A_M=\sum_{x\in M}D_x$. The linear span $\mathscr D_{\rm fin}$ of finite-excitation vectors whose excited factors are in $D(D_x)$ is contained in $D(A)$ and $A\xi=\lim_M A_M\xi$ on it.
\end{lemma}
\begin{proof}
By the spectral theorem and centering,
\[|1-\langle\Omega_x,e^{iuD_x}\Omega_x\rangle|\le\tfrac12 u^2\|D_x\Omega_x\|^2.\]
Set $U_M(u)=\prod_{x\in M}e^{iuD_x}$. For $M\subset M'$, the squared norm of the difference on the vacuum is $2-2\operatorname{Re}\prod_{x\in M'\setminus M}\langle\Omega_x,e^{iuD_x}\Omega_x\rangle$, bounded by $u^2\sum_{x\in M'\setminus M}\|D_x\Omega_x\|^2$ using the preceding estimate and $|1-\prod_jz_j|\le\sum_j|1-z_j|$ ($|z_j|\le1$). The same tail estimate holds on finite-excitation vectors when $M$ contains their excitation region. Density and isometry give a strong limit; existence of the limit for negative $u$ makes it unitary. The group law follows from strong continuity of multiplication, and strong continuity in time follows from uniform convergence on compact $u$ intervals. Stone's theorem gives the generator $A$. The Laplace representation and dominated convergence give strong resolvent convergence.
On finite-excitation vectors, cross terms between different sites outside the excitation region vanish by centering, so the squared norm of the tail is $\|\xi\|^2\sum_{x\in M'\setminus M}\|D_x\Omega_x\|^2$ (use a common finite excitation region for linear combinations). Thus $A_M\xi\to\eta$ for some $\eta$. Applying the strong resolvent limit to $(i\lambda-A_M)^{-1}(i\lambda\xi-A_M\xi)=\xi$ gives $(i\lambda-A)^{-1}(i\lambda\xi-\eta)=\xi$. Hence $\xi\in D(A)$ and $A\xi=\eta$. No core property is needed.
\end{proof}
\begin{proposition}[Strong limits in all $\ell^2$ directions for uncoupled oscillators]\label{prop:l2strong}
For any $F=(f,p)\in X$ and $t\in\mathbb R$, the free-boundary approximation $\alpha_t^\Lambda(R(\lambda,F))$ has a strong* limit. Finite perturbation approximations with the fixed infinite harmonic flow have the same strong* limit. In particular, for $F=(0,f)$ the limit is
\[R_t(f)=(i\lambda-A_t(f))^{-1},\qquad e^{iuA_t(f)}=\bigotimes_x e^{iuf_xP_x(t)}.\]
\end{proposition}
\begin{proof}
 Set $c_t^{\rm vac}=1+\|Q(t)\Omega_0\|+\|P(t)\Omega_0\|+\|Q\Omega_0\|+\|P\Omega_0\|$. The same constant bounds the free-rotated fields on the free vacuum, which is invariant under the free evolution.

The one-site operator $D_{t,x}=f_xQ(t)+p_xP(t)$ is a self-adjoint unitary conjugate of the local free field $f_xQ+p_xP$. By parity and Lemma\ \ref{lem:formdomain}, the vacuum is in its domain and its expectation vanishes; also $\|D_{t,x}\Omega_0\|\le c_t^{\rm vac}\|(f_x,p_x)\|$. Lemma\ \ref{lem:tensor} applies. The Weyl unitary of the finite-volume evolved field is the product of $e^{iuD_{t,x}}$ inside $\Lambda$ and $e^{iuD_{0,x}}$ outside. In the fixed free-flow approximation the exterior linear fields undergo free evolution. All are centered and their second moments on the vacuum are uniformly bounded by $(c_t^{\rm vac})^2\|F_x\|^2$. Fix finite $M$ containing the excitation region; for $\Lambda\supset M$ all three products agree inside $M$. Approximating each exterior product by the identity incurs an error on the vacuum at most $|u|c_t^{\rm vac}(\sum_{x\notin M}\|F_x\|^2)^{1/2}$. Hence as $M\uparrow\mathcal V$, the Weyl unitaries have the same strong limit. The Laplace representation and adjoints give the conclusion.
\end{proof}
Strong* limits on all of $\R_2$ follow by polynomials and uniform boundedness, but the image need not belong to $\R_2$. It also does not follow immediately that the limit map on $\R_2$ extends to a normal automorphism of the entire bicommutant.

\subsection{Centering and classification at all times}
We now drop evenness, assume $g\ne0$ and $V\ne0$, and retain the preceding regularity conditions. Write $\langle A\rangle_0=\langle\Omega_0,A\Omega_0\rangle$. For $z=(q,p)\in\mathbb R^2$, let $U(z)$ be a Weyl displacement satisfying $U(z)QU(z)^*=Q+qI$ and $U(z)PU(z)^*=P+pI$. Put $\mathbf m_t=\langle(Q(t),P(t))\rangle_0$ and replace the local field $D_{t,x}=F_x\cdot(Q(t),P(t))$ by $\widetilde D_{t,x}=D_{t,x}-F_x\cdot\mathbf m_t$. Its infinite sum $\widetilde A_t(F)$ exists by Lemma\ \ref{lem:tensor}.
\begin{proposition}[Existence of the uncentered limit]\label{res:auto-55}
For the directed set of all finite subsets, the uncentered resolvents converge strongly to a nonzero operator if and only if $\sum_x|F_x\cdot\mathbf m_t|<\infty$.
\end{proposition}
\begin{proof}
Apply the product estimates of Proposition\ \ref{prop:l2strong} to the centered local fields. The uncentered approximation is the centered approximation plus the scalar $c_M=\sum_{x\in M}F_x\cdot\mathbf m_t$. If $c_M\to c$, the resolvent identity gives the limit $(i\lambda-\widetilde A_t-c)^{-1}$. Along subnets with $|c_M|\to\infty$, the centered approximations are uniformly bounded in their action on finite-excitation vectors $\xi$, so the resolvent identity implies a zero strong limit. Different finite cluster values of the scalar subnet yield different resolvents. Compactness of the extended real line $[-\infty,+\infty]$ ensures every subnet has a convergent further subnet. If a nonzero strong limit of the resolvents exists, infinity cannot be a cluster value, and finite cluster values are unique by injective dependence of the resolvent on the scalar shift. Thus $c_M$ converges to that real number. Unconditional convergence of a real series is equivalent to absolute convergence.
\end{proof}
\begin{lemma}[Rigidity of the relative evolution]\label{res:auto-56}
Let $\Gamma_t=e^{ith}e^{-ith_0}$. Then $\Gamma_t-I$ is compact. If $w\cdot(B_t^Q,B_t^P)$ is scalar for some nonzero $w\in\mathbb R^2$, then $\Gamma_t=I$.
\end{lemma}
\begin{proof}
Put $K(s)=g\alpha_s^0(V(Q))$. The cyclic space of the one-site free flow is two-dimensional and nondegenerate, so Main I gives compactness of $\int_r^s K(u)du$ on every finite interval. The cocycle satisfies the strong integral equation
\[\Gamma_t=I+i\int_0^t\Gamma_sK(s)ds\]
and $\|\Gamma_t-\Gamma_r\|\le |g|\|V\|_\infty|t-r|$. Thus the partition sum $i\sum_j\Gamma_{s_j}\int_{s_j}^{s_{j+1}}K(s)ds$ is compact, and its error is bounded by the product of $|t|\sup_s\|K(s)\|$ and the modulus of continuity of $\Gamma$ at the mesh size. Taking the norm limit proves compactness of $\Gamma_t-I$. Negative times are analogous with reversed orientation.
Suppose $w\cdot(B_t^Q,B_t^P)=cI$ for nonzero $w$. Lemma\ \ref{lem:bounded-correction} gives equality of self-adjoint operators $\Gamma_t A\Gamma_t^*=A+cI$, where $A=\alpha_t^0(w_1Q+w_2P)$. The free flow is invertible, so $A$ is a nonzero linear field. Functional calculus yields
\[\Gamma_t e^{iuA}\Gamma_t^*-e^{iuA}=(e^{iuc}-1)e^{iuA}.\]
The left-hand side is compact because it equals $(\Gamma_t-I)e^{iuA}\Gamma_t^*+e^{iuA}(\Gamma_t^*-I)$. A unitary on an infinite-dimensional Hilbert space is not compact, so $e^{iuc}=1$ for all $u$ and $c=0$. Thus $\Gamma_t-I$ commutes with all spectral projections of $A$. Since $A$ is unitarily equivalent to the position operator, its commutant consists of multiplication operators on a Lebesgue measure space. A nonzero bounded multiplication operator is not compact: partition a positive-measure set where the absolute value of its multiplier is at least $\delta>0$ into disjoint sets of positive finite measure, and take their normalized indicator functions. Their images are mutually orthogonal and have norms bounded below by $\delta$. Hence $\Gamma_t-I=0$.
\end{proof}
\begin{theorem}[Main Theorem V: All-time classification of centered resolvents]\label{thm:alltime}
Assume $J=0$, $g\ne0$ and $0\ne V\in C_0(\mathbb R;\mathbb R)\cap C^1$ with bounded derivative. In the free product representation, let $\widetilde R_t=(i\lambda-\widetilde A_t(F))^{-1}$. For every $t\in\mathbb R$, $F\in X$, and $\lambda\ne0$,
\[\widetilde R_t\in\R_2\quad\Longleftrightarrow\quad F\in X_1\ \text{or}\ \Gamma_t=I.\]
If the right-hand side fails, the distance is $1/(2|\lambda|)$.
\end{theorem}
\begin{proof}
\textit{Step 1: Centered corrections and sufficiency.}
Put $B_x(F_x)=f_x B_{t,x}^Q+p_x B_{t,x}^P$ and $\widetilde B_x=B_x(F_x)-F_x\cdot\mathbf m_t I$. The vacuum expectation of the free linear field is zero, so $\langle\widetilde B_x\rangle_0=0$. At each site $\widetilde D_{t,x}=\phi_x(T_tF_x)+\widetilde B_x$, and $\|\widetilde B_x\|\le 2K_t\|F_x\|$. If $F\in X_1$, the series $\sum_x\widetilde B_x$ converges in norm; Proposition\ \ref{prop:l1preserve} and the scalar shift give $\widetilde R_t\in\R_2$. If $\Gamma_t=I$, then $B_t^Q=B_t^P=0$ and $\mathbf m_t=0$, and the centered field is precisely the free field $\phi(T_tF)$.

\textit{Step 2: Detection of all directions by coherent states.}
Suppose $\Gamma_t\ne I$. Define \[b(z)=\langle U(z)(B_t^Q,B_t^P)U(z)^*\rangle_0-\mathbf m_t.\] Then $b(0)=0$ and $b$ is bounded. If $\operatorname{span}\{b(z)\}\ne\mathbb R^2$, a nonzero orthogonal vector $w$ yields a bounded self-adjoint operator $D=w\cdot((B_t^Q,B_t^P)-\mathbf m_t)$ with all coherent-state expectations zero. In the Hermite basis $(e_n)$, normalized coherent states are \[\Omega_\zeta=e^{-|\zeta|^2/2}\sum_n\zeta^n e_n/\sqrt{n!}\] (physical displacements and complex coordinates $\zeta$ are related by an invertible linear transformation). Therefore
\[e^{|\zeta|^2}\langle\Omega_\zeta,D\Omega_\zeta\rangle
=\sum_{j,k\ge0}\frac{\bar\zeta^j\zeta^k}{\sqrt{j!k!}}\langle e_j,De_k\rangle .\]
The matrix elements are bounded by $\|D\|$, and the series converges absolutely and uniformly on every compact set. Termwise differentiation by Wirtinger derivatives of any fixed order is justified because factorial decay dominates polynomial growth. Applying $\partial_{\bar\zeta}^j\partial_\zeta^k$ at zero shows that every coefficient vanishes, hence $D=0$. Then $w\cdot(B_t^Q,B_t^P)$ is scalar, contradicting rigidity of the relative evolution. Thus the values of $b$ span $\mathbb R^2$. In particular, choose independent $b(z_1),b(z_2)$; compactness of the unit circle gives some $c>0$ such that
\[\max_{j=1,2}|w\cdot b(z_j)|\ge c\|w\|\quad(w\in\mathbb R^2).\]

\textit{Step 3: Divergence under finitely many linear constraints.}
Suppose $F\notin X_1$. At every site choose an index $j$ attaining the maximum and a sign $\eta\in\{-1,1\}$, partitioning into four sets. At least one, $S$, satisfies $\sum_{x\in S}\|F_x\|=\infty$ and $\eta F_x\cdot b(z_j)\ge c\|F_x\|$. Fix an arbitrary finite-dimensional nondegenerate $E\subset X$ and set $L=E+\mathbb RT_tF$. Choose a basis $H_1,\ldots,H_N$ of $L$ and write $v_{x,k}=(H_{1,x,k},\ldots,H_{N,x,k})^\top$ ($k=1,2$). Select a basis of the span of these column vectors in the tail $x>n$ from at most $N$ coordinate pairs, and denote the corresponding site set by $C_n$. Choose finite $M_n$ from $S\cap\{x>n\}\setminus C_n$ and put the same displacement $z_j$ at each of its sites. The residual linear constraint $\sum_{x\in M_n}\sum_k(z_j)_kv_{x,k}$ lies in the span of the selected basis, so it can be canceled by shifts on $C_n$. Denote the resulting finite-support sequence by $z^{(n)}$. It satisfies $\operatorname{supp}z^{(n)}\subset\{x>n\}$ and $z^{(n)}\perp L$. Since the nonlinear contribution of correction sites is at most $\sup_z\|b(z)\|\sum_{x\in C_n}\|F_x\|$, taking $M_n$ sufficiently large ensures
\[\eta c_n:=\eta\sum_x F_x\cdot b(z_x^{(n)})\ge n\]
The correction shifts are unrestricted in magnitude, but their nonlinear contribution is controlled by this estimate.

\textit{Step 4: Strong vanishing.}
The operator $U_n=\prod_x U(z_x^{(n)})$ is a finite product and fixes $\R(E,\sigma)$ and $\phi(T_tF)$ because $z^{(n)}\perp L$. By the finite-site tensor decomposition,
\[U_n\widetilde A_t(F)U_n^*=\widetilde A_t(F)+D_n,\qquad
D_n=\sum_x(U(z_x^{(n)})B_x(F_x)U(z_x^{(n)})^*-B_x(F_x)).\]
More precisely, decompose the infinite tensor product unitary group into the finite support of the shift and its complement. The shift acts only on the former; changes in local fields are sums of differences of bounded corrections and scalars. The sum of scalar shifts of the free linear fields is zero because $z^{(n)}\perp T_tF$. The generator of the complementary product is unchanged, so the displayed equality holds as an equality of self-adjoint operators by the finite-site operator equalities and functional calculus of tensor sums.
We have $\langle D_n\rangle_0=c_n$. The norm of each local correction difference is at most $2K_t\|F_x\|$, and the vacuum variance of its centered version is bounded by the squared norm of the difference. For finite-excitation vectors $\xi$, the excitation region and support of the shift are disjoint for sufficiently large $n$, so cross inner products of centered terms at different sites vanish and
\[\|(D_n-c_n I)\xi\|^2\le 4K_t^2\|\xi\|^2\sum_{x>n}\|F_x\|^2\to0.\]
By Lemma~\ref{lem:tensor}, the span of finite-excitation tensors with excited factors in the local field domains is dense and contained in $D(\widetilde A_t(F))$. Since $D_n$ is bounded and the tensor decomposition proves equality of self-adjoint operators, the same vectors belong to $D(\widetilde A_t(F)+D_n)$. Put $A_n=\widetilde A_t(F)+D_n$ and $R_n=(i\lambda-A_n)^{-1}$. On this dense set,
\[(i\lambda-c_n)R_n\xi=\xi+R_n(\widetilde A_t(F)+D_n-c_n I)\xi\]
The norm of the right-hand side is uniformly bounded in $n$, and $|c_n|\to\infty$ implies $R_n\xi\to0$. The bound $\|R_n\|\le1/|\lambda|$ extends this to the whole space, and the same estimate holds for $-\lambda$. Thus $U_n\widetilde R_tU_n^*\to0$ strongly*.

\textit{Step 5: Exact distance.}
Since Step 4 holds for arbitrary $E$, Lemma\ \ref{lem:distance} gives $\operatorname{dist}(\widetilde R_t,\R_2)\ge\|\widetilde R_t\|/2$. As $F\ne0$, a nonzero one-site linear field has spectrum $\mathbb R$, unchanged by time evolution and scalar shifts. For the tensor sum of that site and the remaining sites, fix any spectral point $b$ of the remaining self-adjoint generator and take tensor products of approximate eigenvectors at $a-b$ on the one site and at $b$ on the remainder. Every $a\in\mathbb R$ then belongs to the full spectrum. Hence $\|\widetilde R_t\|=1/|\lambda|$. On the other hand, for any resolvent $R$ of a self-adjoint operator, $\|R+iI/(2\lambda)\|=1/(2|\lambda|)$ by the spectral theorem (Cayley transform). Scalars belong to $\R_2$, so the upper bound matches. This proves necessity and the distance equality.
\end{proof}
\begin{remark} The centered resolvents in Theorem~\ref{thm:alltime} are defined in the free product representation. Their existence and membership at an individual time do not by themselves give a group of automorphisms on $\R_2$; centering removes a time-dependent scalar contribution, and the theorem makes no such group assertion. \end{remark}
\begin{corollary}[Small nonzero times for even potentials]\label{thm:general-field}
If $V$ is even, nonzero and satisfies the assumptions of Main V, the uncentered resolvents of Proposition~\ref{prop:l2strong} belong to $\R_2$ at all sufficiently small nonzero times precisely for $F\in X_1$. The time interval is independent of $F$ and $\lambda$. For $F\notin X_1$ their distance is $1/(2|\lambda|)$, and neither finite-volume approximation converges in norm.
\end{corollary}
\begin{proof}
Parity implies $\mathbf m_t=0$. The relative evolution satisfies $(\Gamma_t-I)/t\to igV(Q)$ strongly, which is nonzero. Thus $\Gamma_t\ne I$ throughout a punctured neighborhood of zero. Apply Theorem~\ref{thm:alltime}; each finite approximation lies in $\R_2$ by Corollary~\ref{thm:finite-invariance} and the free flow, so norm convergence would contradict non-membership.
\end{proof}

\subsection{Exceptional times and the one-site spectrum}
\begin{theorem}[Spectral classification of exceptional times]\label{thm:exception}
Let $E_n$ be the increasing eigenvalues of $h$ and $\delta_n=E_n-\omega(n+1/2)$. The set of exceptional times $\mathcal T_{\mathrm{exc}}=\{t:\Gamma_t=I\}$ is a closed additive subgroup, with $\mathcal T_{\mathrm{exc}}\subset (\pi/\omega)\mathbb Z$. For non-even $V$, a time $t=2\pi k/\omega$ is exceptional if and only if $k\delta_n/\omega\in\mathbb Z$ for all $n$. For even $V$, a time $t=\pi k/\omega$ is exceptional if and only if $k\delta_n/(2\omega)\in\mathbb Z$ for all $n$.
\end{theorem}
\begin{proof}
The subgroup property and closedness follow from properties of the unitary groups. At exceptional times $e^{ith_0}$ commutes with $h$, hence with $V(Q)$. By the free flow, $V(Q\cos\omega t+P\sin\omega t/(m\omega))=V(Q)$. If $\sin\omega t\ne0$, momentum translations shift the argument on the left arbitrarily, forcing $V$ to be constant, contrary to the nonzero $C_0$ assumption. At odd half-periods, $V(-Q)=V(Q)$ is necessary. At full periods the free evolution is scalar, and the spectral theorem yields the congruence condition. For even potentials the one-dimensional oscillation theorem gives parity $(-1)^n$ for the $n$th eigenstate, yielding the analogous half-period congruence condition.
\end{proof}

The high-energy asymptotics of bounded perturbations of the harmonic oscillator were studied by Klein, Korotyaev and Pokrovski \cite{KKP}, who obtained a more precise expansion under additional assumptions on the derivative and primitive of the potential. In particular, after rescaling, their expansion implies the following limit for smooth compactly supported potentials by dominated convergence; uniform approximation in $C_0$ and the min--max principle then extend the limit to all real $C_0$ potentials. We give the approximation argument explicitly.

\begin{lemma}[High-energy eigenvalue shifts]\label{lem:spectral-shift}
Assuming only $V\in C_0(\mathbb R;\mathbb R)$, we have $\delta_n\to0$.
\end{lemma}
\begin{proof}
For $V\in C_c^\infty(\mathbb R;\mathbb R)$, the spectral asymptotic formula of \cite{KKP}, after rescaling, gives $\delta_n\to0$ by dominated convergence. For general $V\in C_0(\mathbb R;\mathbb R)$ choose $V_j\in C_c^\infty(\mathbb R;\mathbb R)$ with $\|V_j-V\|_\infty\to0$. The min--max principle yields
\[|E_n(V)-E_n(V_j)|\le |g|\|V-V_j\|_\infty.\]
Thus $\limsup_n|\delta_n|\le |g|\|V-V_j\|_\infty$, and letting $j\to\infty$ proves the assertion.
\end{proof}
\begin{corollary}[Arithmetic classification of exceptional times]\label{cor:arithmetic-period}
Assume $gV\ne0$. Existence of a nonzero exceptional time is equivalent to $\delta_n=0$ for all sufficiently large $n$ and $\delta_n/\omega\in\mathbb Q$ for all $n$. In this case, the smallest positive exceptional time for non-even $V$ is
\[\tau=\frac{2\pi}{\omega}\operatorname{lcm}_{n\ge0}\operatorname{den}(\delta_n/\omega),\]
and for even $V$ it is
\[\tau=\frac{\pi}{\omega}\operatorname{lcm}_{n\ge0}\operatorname{den}(\delta_n/(2\omega)).\]
Here $\operatorname{den}$ denotes the denominator in lowest terms, with $\operatorname{den}(0)=1$. For nonzero $gV$ of constant sign, $\mathcal T_{\mathrm{exc}}=\{0\}$.
\end{corollary}
\begin{proof}
If $t\ne0$ is exceptional, Theorem\ \ref{thm:exception} gives $t\delta_n\in2\pi\mathbb Z$. By Lemma\ \ref{lem:spectral-shift} the left-hand side tends to zero and therefore is exactly zero for sufficiently large $n$. As $t$ is an integer multiple of $\pi/\omega$, the remaining shifts are rational multiples of $\omega$. Conversely, if the finitely many nonzero shifts are all rational multiples, the least common multiple of their reduced denominators is finite; substitution into the congruence conditions of Theorem\ \ref{thm:exception} gives the stated smallest times. For nonzero nonnegative $gV$, it is strictly positive on some open interval, and uniqueness of solutions to the differential equation prevents an eigenfunction from vanishing on that entire interval. Thus the Hellmann--Feynman derivative is strictly positive for every $r,n$, giving $\delta_n>0$. The negative case merely reverses the sign. Both contradict eventual equality of eigenvalues.
\end{proof}

\subsection{Realization of exceptional periods by deformation of the ground eigenvalue}
In dimensionless units put $H_0=(-d^2/dx^2+x^2)/2$, absorbing $g$ into the potential. Darboux factorization is a known technique; here we use it to realize exceptional times.
\begin{theorem}[Realization of every integer multiple of the half-period]\label{thm:darboux-period}
For every $q\in\mathbb N$, there exists a nonzero real even $V\in C^\infty\cap C_0$ with $V'\in C_0$ whose exceptional time set is $q\pi\mathbb Z$. There also exists a sign-changing potential in the same class with exceptional time set $\{0\}$. In physical units multiply the times by $1/\omega$.
\end{theorem}
\begin{proof}
\textit{Step 1: Positive seed function.}
Let $\alpha>0$, $\varepsilon=1/2-\alpha$, and $H_1=H_0+1$. We construct a positive even solution of $H_1u=\varepsilon u$, i.e. $u''=(x^2+1+2\alpha)u$, satisfying $u(0)=1$. Substitution $u=e^{x^2/2}v$ gives $v''+2xv'-2\alpha v=0$. Take
\[v(x)=C_\alpha\int_{\mathbb R}|y|^\alpha e^{-(y-x)^2}dy\]
where $C_\alpha$ is the positive constant giving $v(0)=1$. Differentiating the Gaussian kernel under the integral gives $v''+2xv'=C_\alpha\int |y|^\alpha(4y(y-x)-2)e^{-(y-x)^2}dy$. Use $y\partial_y e^{-(y-x)^2}=-2y(y-x)e^{-(y-x)^2}$ and integrate by parts to obtain $2\alpha v$. The function $y|y|^\alpha$ is continuously differentiable at zero and the boundary terms vanish. The function $v$ is positive, even, and smooth.

\textit{Step 2: Asymptotics including derivatives.}
Let $x\to+\infty$. Write $y=x+s$ and split into $|s|\le x/2$ and its complement. For $k=0,1,2,3$, $v^{(k)}(x)=C_\alpha\int |x+s|^\alpha H_k(s)e^{-s^2}ds$, where $H_k$ is the physicists' Hermite polynomial. The exterior integral is bounded by polynomially weighted Gaussian tails and decays faster than any inverse power. On the interior expand $(x+s)^\alpha=x^\alpha(1+s/x)^\alpha$ in $s/x$ to order $k+1$. The remainder is bounded by $C_{\alpha,k}x^{\alpha-k-2}|s|^{k+2}$ and is integrable against the Gaussian and polynomial. By Hermite orthogonality (integration by parts using Rodrigues' formula), moments of order $j<k$ vanish, the moment of order $j=k$ equals $k!\sqrt\pi$, and that of order $j=k+1$ vanishes by parity. Consequently,
\[v^{(k)}(x)=C_\alpha\sqrt\pi\,\alpha(\alpha-1)\cdots(\alpha-k+1)x^{\alpha-k}+O(x^{\alpha-k-2})\]
for all $k=0,1,2,3$. For $k=0$ the empty product is one. Evenness gives the analogous asymptotics at negative infinity. Writing $W=u'/u=x+v'/v$ and using these estimates when differentiating the quotient gives
\[W=x+\alpha/x+O(|x|^{-3}),\quad W'=1-\alpha/x^2+O(|x|^{-4}),\quad W''=2\alpha/x^3+O(|x|^{-5}).\]
In particular, $V_\alpha=1-W'$ is smooth and even, with $V_\alpha=\alpha/x^2+O(|x|^{-4})$ and $V_\alpha'=-2\alpha/x^3+O(|x|^{-5})$. At the origin $W(0)=0$ and $W'(0)=1+2\alpha$, so $V_\alpha(0)=-2\alpha<0$, while the potential is positive at infinity.

\textit{Step 3: Closed operators and spectrum.}
Let $B$ be the closure of $(d/dx-W)/\sqrt2$ on $C_c^\infty(\mathbb R)$. Its formal adjoint is $(-d/dx-W)/\sqrt2$, so the initial operator has a dense adjoint domain and is closable. By the Riccati equation $W'+W^2=x^2+1+2\alpha$, on $C_c^\infty$,
\[B^*B=H_1-\varepsilon,\qquad BB^*=H_0+V_\alpha-\varepsilon.\]
Both product domains contain $C_c^\infty$: $B$ and its formal adjoint preserve that space, and $B^*$ extends the formal adjoint. The operators $B^*B,BB^*$ are nonnegative self-adjoint. The Schr\"odinger operators on the right are essentially self-adjoint on $C_c^\infty$ (the harmonic oscillator core and bounded perturbation), so uniqueness of self-adjoint extension establishes equality as self-adjoint operators. We have $B^*B=H_1-\varepsilon\ge(1+\alpha)I$. The kernel of $B^*$ consists of $L^2$ functions satisfying $\psi'+W\psi=0$ distributionally, hence scalar multiples of $u^{-1}$. Step 2 gives $u^{-1}\in L^2$; indeed it belongs to $D(B^*)$ and $B^*u^{-1}=0$ (integration by parts on test functions and the definition of the closure of $B$). Polar decomposition makes the nonzero parts of $B^*B$ and $BB^*$ unitarily equivalent. Therefore
\[\operatorname{spec}(H_0+V_\alpha)=\{1/2-\alpha,3/2,5/2,\ldots\}.\]
\textit{Step 4: Exceptional periods.}
The eigenvalue shifts are $\delta_0=-\alpha$ and $\delta_n=0$ ($n\ge1$). With $\alpha=2/q$, the condition in Theorem\ \ref{thm:exception} becomes $k\alpha/2=k/q\in\mathbb Z$, so the exceptional set is $q\pi\mathbb Z$. With $\alpha=\sqrt2$, no nonzero integer $k$ satisfies the condition. In general physical units use the scaling $x=\sqrt{m\omega}\,Q$ and the potential $\omega V_\alpha(x)$.
\end{proof}

\begin{proposition}[Completely isospectral deformation and parity]\label{prop:mielnik}
Let $c>0$, $u_c(x)=c+\int_{-\infty}^x e^{-y^2}dy$, and $V_c=-(\log u_c)''$. This is a Mielnik-type isospectral deformation \cite{Mielnik}; all eigenvalues of $H_0+V_c$ and $H_0$ coincide. Nevertheless $V_c$ is nonzero and non-even, and its exceptional time set is $2\pi\mathbb Z$.
\end{proposition}
\begin{proof}
The spectral equality follows from Mielnik's isospectral construction \cite{Mielnik}. Set $f=u_c'/u_c$. Since $u_c$ is bounded above and bounded away from zero, $f$ and its derivatives decrease rapidly, so $V_c=-f'\in C_0(\mathbb R;\mathbb R)$. If $V_c$ were even, $f(x)+f(-x)$ would be constant, hence zero by decay, contradicting $f>0$. In particular $V_c\ne0$. Theorem~\ref{thm:exception} now gives the stated exceptional times.
\end{proof}

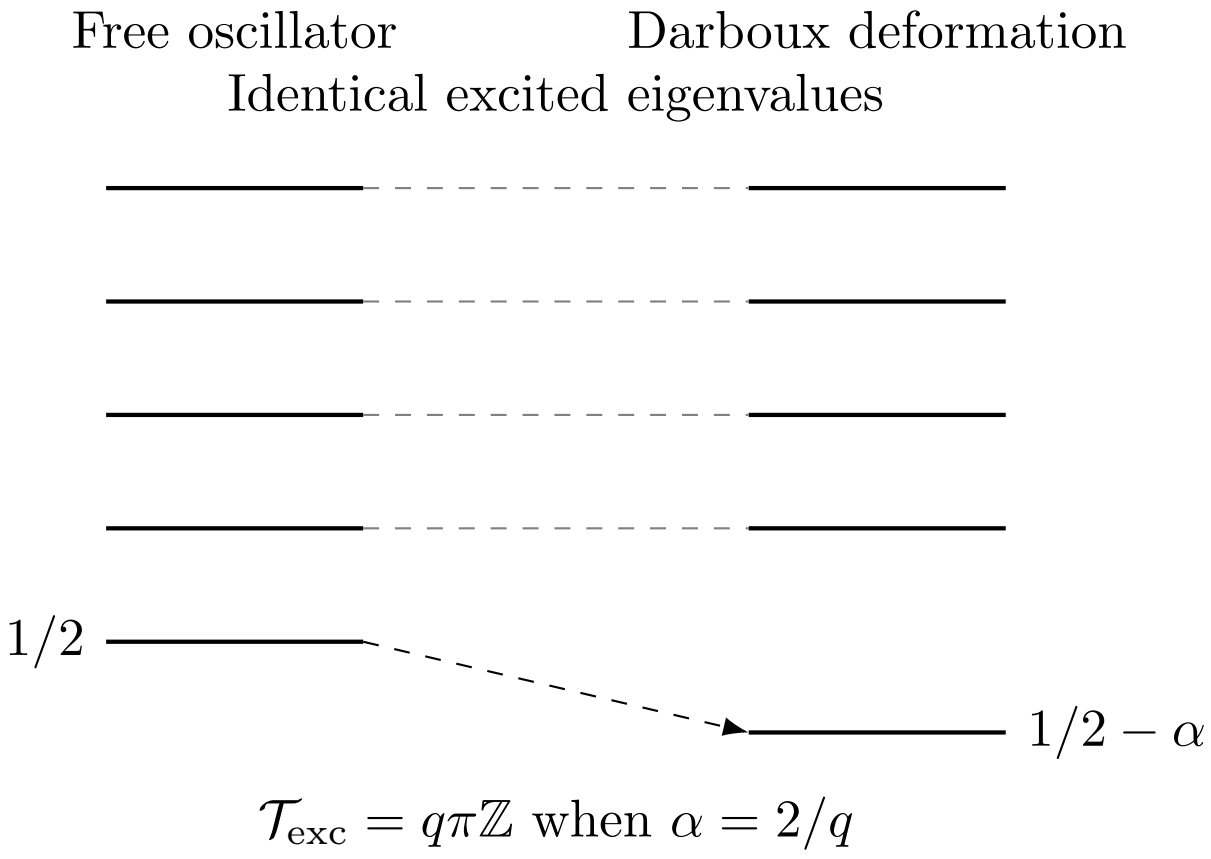
\begin{figure}[htbp]
\centering
\begin{tikzpicture}[>=Latex, x=0.85cm,y=0.75cm, every node/.style={font=\small}]
\node at (1,5.4) {Free oscillator};\node at (6,5.4) {Darboux deformation};
\foreach \n in {1,2,3,4} {\draw[thick] (0,\n)--(2,\n);\draw[thick] (5,\n)--(7,\n);\draw[dashed,gray] (2,\n)--(5,\n);}
\draw[thick] (0,0)--(2,0) node[left,pos=0] {$1/2$};
\draw[thick] (5,-0.8)--(7,-0.8) node[right] {$1/2-\alpha$};
\draw[dashed,->] (2,0)--(5,-0.8);\node at (3.5,4.8) {Identical excited eigenvalues};
\node[align=center] at (3.5,-1.6) {$\mathcal T_{\mathrm{exc}}=q\pi\mathbb Z$ when $\alpha=2/q$};
\end{tikzpicture}
\caption{Deformation shifting only the ground eigenvalue and realization of exceptional times (schematic, in dimensionless units).}
\end{figure}

\section{Conclusion and Outlook}
We have shown through two mechanisms that extending the quasi-local algebra to the resolvent algebra of a Hilbert space in order to preserve free linear flows need not accommodate anharmonic dynamics. The first obstruction is infinite dimensionality of cyclic spaces and arises already for finitely many bounded perturbations. The second is accumulation of infinitely many local bounded nonlinear corrections beyond finite-dimensional linear constraints; it occurs even when the frequency measure of uncoupled oscillators is concentrated at a single point. The first criterion is finite support of the frequency measure, or for general measures vanishing of the average outside the finite-dimensionally concentrated component (Theorem\ \ref{thm:measure-infinite}). The second is absolute summability of the centered field coefficients or an exceptional time (Theorem\ \ref{thm:alltime}). Both use distance estimates via translations fixing finite-dimensional subalgebras, in the spirit of the known localization morphisms of \cite{GI}. In finite dimensions the general essential-norm localization identity is known; our measure-average formula evaluates its localizations by restricting the measure. Distinguishing them clarifies how finite-volume compactness can coexist with infinite-volume non-invariance.

For harmonic coupling $J>0$, we constructed norm limits in $\ell^1$ directions for the fixed infinite harmonic flow and proved strong* consistency with free-boundary approximations. On the nearest-neighbor lattice, periodic boundaries give the same limit (Proposition~\ref{prop:periodicboundary}). Nontriviality of the limit in the non-invariance proof was ensured by volume-uniform double commutators. For uncoupled systems $J=0$, Theorem~\ref{thm:alltime} classifies centered resolvents, and Corollary~\ref{thm:general-field} gives non-invariance at small nonzero times for even potentials. The results may be summarized as follows (the respective main theorem assumptions apply to nonzero perturbations).
\begin{center}
\begin{tabular}{l|ccc}
Model & $\R_0$ & $\R_1$ & $\R_2$\\\hline
$J=0$, $gV=0$ & Invariant & Invariant & Invariant\\
$J>0$, $gV=0$ & Not invariant (periodic lattice) & Invariant & Invariant\\
$J=0$, $gV\ne0$ & Invariant & Invariant & Not invariant (even $V$)\\
$J>0$, $gV\ne0$ & Not invariant & Not invariant & Not invariant
\end{tabular}
\end{center}
Non-invariance of $\R_0$ under the free lattice flow follows from Lemma~\ref{lem:lattice-local}. Here non-invariance means that the corresponding limit does not define an automorphism group at all times. For anharmonic systems with $J>0$, the fixed local momentum resolvent of Theorem\ \ref{thm:graphmain} is a counterexample for all three algebras. Non-invariance at every nonzero time is not asserted.

By Proposition\ \ref{prop:signed-nonzero}, the first classification requires no nonnegativity: uniform density along infinite-dimensional cyclic orbits excludes complete cancellation. Corollary\ \ref{cor:ideal-spectral} also characterizes the first obstruction by the type I property and existence of a minimal ideal of the cyclic resolvent subalgebra. This follows by applying the static structural classification of \cite{BID} to generator-dependent cyclic spaces; the second accumulative obstruction cannot be excluded by this finite dimensionality alone.

\paragraph{Alternative observable algebras.}
Non-invariance does not mean nonexistence of dynamics. One must consider the bicommutant $\mathcal M_\pi=\pi(\R_2)''$ of a regular representation $\pi$, or a suitably enlarged $C^*$-algebra. Existence of strong* finite-volume limits alone does not guarantee normality, automorphism properties, the group law, or ultraweak continuity on the bicommutant. In particular one must not assume unitary implementation of the full anharmonic infinite-volume dynamics in the free-vacuum Fock representation. The choice of product reference state is important even in uncoupled systems. Existence and representation dependence of normal dynamics, continuous subalgebras, and construction of regular KMS states on them are separate questions. Comparison with the $W^*$-dynamical framework in \cite{N} is a starting point for this direction.

\paragraph{Scope and remaining questions.}
The abstract results require bounded symplectic generators; the coupled-system norm limits require the Fourier moment condition. Non-invariance at every nonzero time and strong* limits in all $\ell^2$ directions for coupled systems remain open. Unbounded on-site polynomial potentials and equilibrium-state questions, including regular KMS states and phase transitions, are outside the scope of this paper. Exceptional times are classified arithmetically in Corollary~\ref{cor:arithmetic-period}; Proposition~\ref{prop:mielnik} also gives a completely isospectral example. Appendix B records an independent comparison with a position-potential-only model (Proposition~\ref{prop:toy}).

\appendix
\section{Lieb--Robinson Estimates for Anharmonic Oscillator Systems on Graphs}\label{app:lr}
\subsection{Basic weighted-kernel estimates}
From $\|(AC)_{xy}\|\le\sum_z\|A_{xz}\|\|C_{zy}\|$ and the triangle inequality for distance, taking weighted row and column sums gives $\|AC\|_\mu\le\|A\|_\mu\|C\|_\mu$. By the Schur test the $\ell^2$ operator norm is also bounded by $\|A\|_\mu$. Diagonal blocks of $B$ have norm at most $\max\{m^{-1},a+JD\}$ and adjacent blocks at most $J$, proving the first part of \eqref{eq:weighted-b}; the exponential series gives the second. Symplectic invariance and $|s-r|\le2T$ yield \eqref{eq:weighted-k}. Componentwise Cauchy--Schwarz gives \eqref{eq:initial-kernel}. The same argument holds with free boundaries.

\subsection{Proof of \ref{lem:comm-integral}}
\begin{proof}
The operator $L_r=W(H)^*K_M(r)W(H)-K_M(r)$ is self-adjoint and $[K_M(r),W(H)]=W(H)L_r$. Let $C_r=[\gamma^M_{r,s}(W(H)),D_1]$. Strong differentiation gives
\[ C_r'=ig C_r\gamma^M_{r,s}(L_r)+ig\gamma^M_{r,s}(W(H))[\gamma^M_{r,s}(L_r),D_1].\]
The right coefficient of the first term is self-adjoint. Put $A_r=g\gamma^M_{r,s}(L_r)$ and take the Dyson solution of $Z_r'=iZ_r A_r$, $Z_s=I$. The coefficient is strongly continuous and bounded, so the solution is unitary and strongly differentiable, with $(Z_r^*)'=-iA_rZ_r^*$. Differentiating $C_r Z_r^*$ vectorwise cancels the homogeneous term. Integrate the remaining strongly continuous inhomogeneous term, multiply on the right by $Z_t$, and take norms to obtain
\[\|C_t\|\le\|C_s\|+|g|\int_s^t\|[\gamma^M_{r,s}(L_r),D_1]\|dr.\]
By the Weyl relations,
\[ L_r=\frac1{2\pi}\sum_{x\in M}\int\widehat V(u)(e^{iu\sigma(H,G_{r,x})}-1)W(uG_{r,x})du.\]
The Fourier integral is strong and can be interchanged with commutators and unitary conjugations. Using $|e^{i\theta}-1|\le|\theta|$ yields \eqref{eq:lr-iterate}. The norm integrand is measurable because the norm of a strongly continuous operator family is lower semicontinuous.
\end{proof}

\subsection{Proof of \ref{prop:weighted-lr}}
\begin{proof}
Iterate \eqref{eq:lr-iterate}. The initial term is bounded by $|uv|k_{a_1,b_1}(x,y)$ by the Weyl relations. After $n$ iterations the contribution of the initial term is
\begin{align*}
 |uv|(|g|M_2)^n\int_{s\le r_n\le\cdots\le r_1\le t}\!
 \sum_{x_1,\ldots,x_n\in M}&k_{a_1,r_1}(x,x_1)k_{r_1,r_2}(x_1,x_2)\\[-2pt]
 &\cdots k_{r_n,b_1}(x_n,y)\,d\boldsymbol r.
\end{align*}
Each intermediate Fourier variable occurs once in the coefficient of the integral inequality and once in the next linear argument, yielding $M_2$. For the remainder bound the last commutator by $2$, so the last Fourier integral produces $M_1$. Specifically, the pointwise bound on the remainder after $n\ge1$ iterations is
\[ 2|u|(|g|C)^n M_2^{n-1}M_1\frac{(t-s)^n}{n!}.
\]
Hence it tends to zero (if $M_2=0$, then $V=0$ and the claim is trivial). First obtain a pointwise infinite series bound and then sum over $y$ by Tonelli for nonnegative terms. Submultiplicativity of the weighted row sums bounds the row sum of the product of kernels by $C^{n+1}$; using simplex volume $(t-s)^n/n!$ gives \eqref{eq:weighted-weyl}.
For general $F$, replace the first kernel by \eqref{eq:initial-kernel}. For each initial vertex $y$, estimate the weighted row sum over $x$ of the kernel product in the same way. If $x\in L$, then $d(y,x)\ge d(y,L)$, and the row sum of the initial free propagation is at most $C$. Thus \eqref{eq:tail-weyl} follows. The proof assumes no norm convergence of resolvents under finite-support approximations of $F$.
\end{proof}

\subsection{Proof of \ref{cor:tail-resolvent}}
\begin{proof}
For $\lambda>0$, integrate \eqref{eq:tail-weyl} using the Laplace representation and the Fourier representation of $V$. We have $\int_0^\infty ve^{-\lambda v}dv=\lambda^{-2}$. Negative $\lambda$ follows by adjoints.
\end{proof}

\subsection{Proof of \ref{lem:double}}
\begin{proof}
Assume $\lambda>0$. Apply the Weyl relation $[W(H),W(K)]=-2i\sin(\sigma(H,K)/2)W(H+K)$ and the Fourier--Laplace representations twice. The single commutator is
\begin{align*}
 [V_{s,x},R_F]=\frac1\pi\int_{\mathbb R}du\int_0^\infty dv\,
 \widehat V(u)e^{-\lambda v}\sin\left(\tfrac12uv\sigma(G_{s,x},F)\right)W(uG_{s,x}-vF).
\end{align*}
Its commutator with $V_{r,y}$ is a triple integral with coefficient $-i/\pi^2$, with additional factors $\widehat V(w)\sin(w\sigma(G_{r,y},uG_{s,x}-vF)/2)$ and Weyl operator $W(wG_{r,y}+uG_{s,x}-vF)$. Use $|\sin z|\le|z|$ and
\[|\sigma(G_{r,y},uG_{s,x}-vF)|\le |u||\sigma(G_{r,y},G_{s,x})|+v|\sigma(G_{r,y},F)|\]
Since $\int_0^\infty v e^{-\lambda v}dv=\lambda^{-2}$ and $\int_0^\infty v^2e^{-\lambda v}dv=2\lambda^{-3}$, the definitions of the Fourier moments give \eqref{eq:double}. Negative $\lambda$ follows by adjoints.
\end{proof}

\section{A position-potential-only model: optimal Cauchy obstruction}
The following simple model is independent of \eqref{eq:main-H}, which has a harmonic term. Let $H_M=\sum_{x\in M}V(Q_x)$ with real nonzero $V\in C_0\cap C^1$ and bounded $V'$. Evenness is not needed for failure of norm convergence.
\begin{proposition}[Maximal norm oscillation]\label{prop:toy}
For positive $f\in\ell^2\setminus\ell^1$, $\lambda\ne0$, $t\ne0$, and finite $M$,
\[\sup_{M'\supset M}\|\alpha_t^{M'}(R(\lambda,(0,f)))-\alpha_t^M(R(\lambda,(0,f)))\|=|\lambda|^{-1}.\]
\end{proposition}
\begin{proof}
For any self-adjoint $A$, $(i\lambda-A)^{-1}=(I-U_A)/(2i\lambda)$, with $U_A=(A+i\lambda)(A-i\lambda)^{-1}$ unitary, so the difference is at most $|\lambda|^{-1}$. We show the lower bound. The operator $A_M=P(f)-t\sum_{x\in M}f_xV'(Q_x)$ is a unitary conjugate of $P(f)$. Since $V'\not\equiv0$, choose real normalized $\psi\in C_c^\infty$ such that $b=\langle\psi,V'(Q)\psi\rangle\ne0$. We have $\langle\psi,P\psi\rangle=0$. For any $\delta>0$ and $L>0$ choose finite $N$ disjoint from $M$ with $\sum_N f_x^2<\delta^2$ and $\sum_N f_x>L$. On the product vector $\Psi_N=\bigotimes_{x\in N}\psi$, $\|P_N(f)\Psi_N\|\le\delta\|P\psi\|$, and for $S_N=\sum_N f_xV'(Q_x)$ and $c_N=b\sum_N f_x$, $\|(S_N-c_N)\Psi_N\|\le\delta\|V'\|_\infty$. Put $A_{M,N^c}=P(f\mathbf1_{N^c})-t\sum_{x\in M}f_xV'(Q_x)$ on the exterior tensor factor ($N\cap M=\varnothing$). The exterior part of $A_M$ is a unitary conjugate of a nonzero momentum field and has spectrum $\mathbb R$; choose an approximate eigenvector $\xi$ at zero with $\|A_{M,N^c}\xi\|<\delta$. The normalized product vector $\Xi=\Psi_N\otimes\xi$ is an approximate eigenvector of $A_M$ at zero and of $A_{M\cup N}=A_M-tS_N$ at $-tc_N$. Both residuals are bounded by constants times $\delta$. The resolvent estimate makes the two resolvents on $\Xi$ arbitrarily close to scalar actions by $(i\lambda)^{-1}$ and $(i\lambda+tc_N)^{-1}$. Let $L\to\infty$ and $\delta\to0$ to obtain the desired lower bound.
\end{proof}

For even $V$, the uncentered resolvents in this comparison model converge strongly* in the free product representation by Lemma~\ref{lem:tensor}: the local fields $f_x(P-tV'(Q))$ have zero vacuum mean and square-summable vacuum norms. Their limit has distance $1/(2|\lambda|)$ from $\R_2$ for every $t\ne0$. Indeed, the scalar response $b(r)=-t\langle V'(Q+r)\rangle_0$ is bounded, vanishes at zero by parity, and is not identically zero by the coherent-state injectivity argument of Theorem~\ref{thm:alltime} (momentum displacements leave $V'(Q)$ unchanged). For a fixed $r$ with $b(r)\ne0$, the constraint-correction argument of that theorem uses only this single response on the positive coefficients $f_x$. It yields diverging means and vanishing tail variances while fixing the prescribed finite-dimensional algebra and the free momentum field. The strong vanishing, distance lower bound, and Cayley-transform upper bound follow exactly as in Steps 4--5 there.

\section*{Funding}
The author received no financial support for this research.

\section*{Conflict of Interest}
The author declares no conflict of interest.

\section*{Data Availability}
Data sharing is not applicable to this article as no datasets were generated or analysed during the current study.

\section*{Declaration of generative AI and AI-assisted technologies in the manuscript preparation process}
In preparing this manuscript, the author used ChatGPT (OpenAI) to assist with drafting and editing, manuscript organization, English translation, literature research, and discussion of mathematical arguments and proof strategies. The author is responsible for critically examining AI-generated suggestions, making necessary corrections, and conducting mathematical verification. The author assumes full responsibility for the final content of this paper, including the mathematical results, proofs, and accuracy of citations.

\end{document}